\documentclass[pdflatex,sn-apa]{sn-jnl}

\usepackage{graphicx}
\usepackage{xcolor}
\usepackage{amsmath,amssymb,amsthm}
\usepackage{booktabs}
\usepackage{array}
\usepackage{adjustbox}
\usepackage{flafter}
\usepackage{placeins}
\usepackage[english]{babel}
\hypersetup{hidelinks}
\AtBeginDocument{\renewcommand{\doi}[1]{\url{https://doi.org/#1}}}

\newtheoremstyle{upright}{6pt}{6pt}{\normalfont}{}{\bfseries}{.}{0.5em}{}
\theoremstyle{upright}
\newtheorem{proposition}{Proposition}
\newtheorem{remark}{Remark}

\newsavebox{\compactmathbox}
\newenvironment{compactmath}
  {\par\begin{lrbox}{\compactmathbox}\(\textstyle}
  {\)\end{lrbox}\noindent\makebox[\linewidth][c]{\adjustbox{max width=\linewidth}{\usebox{\compactmathbox}}}\par}
\begin{document}

\title[Delivery Governance and Blockchain Adoption]{Who Should Deliver? Delivery Governance and Blockchain Adoption in a Restaurant-Platform Supply Chain}

\author[1]{\fnm{Enhui} \sur{Ding}}\email{dingeh@mail.nankai.edu.cn}
\equalcont{These authors contributed equally to this work.}
\author[1]{\fnm{Ran} \sur{Gu}}\email{rgu@nankai.edu.cn}
\equalcont{These authors contributed equally to this work.}
\author*[2]{\fnm{Shigui} \sur{Ma}}\email{sma@nankai.edu.cn}

\affil[1]{\orgdiv{NITFID, School of Statistics and Data Science, LPMC, KLMDASR, and AAIS}, \orgname{Nankai University}, \orgaddress{\city{Tianjin}, \postcode{300071}, \country{China}}}
\affil[2]{\orgdiv{College of Tourism and Service Management}, \orgname{Nankai University}, \orgaddress{\city{Tianjin}, \postcode{300350}, \country{China}}}

\makeatletter
\g@addto@macro\auaddress{\par{\normalfont\small ORCID (Shigui Ma): \url{https://orcid.org/0009-0004-8796-5098}\par}}
\makeatother

\abstract{Online food-delivery platforms allocate delivery authority, commissions, technology costs, and investment returns between restaurants and platforms. Reusable packaging illustrates this allocation problem because delivery governance determines who controls last-mile pricing, captures the quality and demand gains from green traceability, and has incentives to invest in blockchain. We develop a continuous-time Stackelberg game in which the restaurant invests in dish quality, the platform invests in delivery-service reputation and decides whether to adopt blockchain, and the delivery provider sets the delivery fee. Whether profit sharing stimulates complementary effort depends on the recipient's effectiveness in building quality or reputation. Platform-provided delivery entails lower initial platform profit but faster subsequent growth, while restaurant-provided delivery yields higher restaurant profit. Blockchain supports meal-box recovery and preserves delivery-service reputation. It increases platform reputation effort in both modes and restaurant quality effort only under restaurant-provided delivery. Higher commissions strengthen the platform's blockchain adoption incentive under platform delivery, whereas high environmental penalties favor restaurant delivery. Effective regulation should combine fines with subsidies or tax credits for blockchain operation and maintenance. Centralization increases blockchain value and coordinates pricing and effort decisions. Cooperation is especially valuable when blockchain costs lie just above decentralized adoption thresholds, as coordination enables adoption.}


\maketitle

\section{Background}
\label{sec:Background}

Online food delivery platforms have evolved from complementary channels into core infrastructure in urban restaurant markets. Platforms such as DoorDash, Uber Eats, and Meituan connect customers, restaurants, and couriers through app-based ordering, matching, payment, and fulfillment systems, and the scale of the market continues to expand rapidly \citep{seghezzi2021demand}. Within this broader online food delivery market, we focus on the restaurant-platform supply chain formed by one restaurant and one delivery platform. For restaurants, this expansion provides a new avenue for market access while creating a new form of dependence on digital intermediaries. It also intensifies the environmental burden of online food delivery: disposable plastic containers, cutlery, and bags have become a visible source of packaging waste \citep{liu2020environmental, song2018packaging}. Reusable packaging offers a potential response when return rates are sufficiently high \citep{camps2021potential}.

Reusable packaging systems depend on reliable returns, yet uncertain return flows, inventory imbalances, and third-party service costs directly affect restaurant participation \citep{becker2024managing}. Reviews likewise identify packaging sustainability and restaurant decision-making as unresolved operational issues in third-party food delivery \citep{chan2025sustainable, seghezzi2021demand}. Recent initiatives illustrate these recovery requirements. Through a partnership between Uber Eats and DeliverZero, consumers select reusable packaging in the app, receive their orders through the usual delivery process, and then return the containers to participating restaurants or arrange collection through DeliverZero \citep{ubereats2023deliverzero}. Seoul's 2021 partnership with Yogiyo similarly involved approximately 100 restaurants in Gangnam: consumers paid a small service fee and requested collection by scanning a QR code on the delivery bag, while the city supported container rental, collection, cleaning, and redistribution \citep{seoul2021yogiyo}. In practice, reusable packaging programs increasingly rely on digital tracking tools to trace container flows and deposits \citep{becker2024managing, behnke2020boundary}. Blockchain traceability can support this process, but deployment entails operating and maintenance costs, and the resulting value is unevenly distributed across the supply chain \citep{li2026forward}. Adoption depends on whether the party bearing its operating and maintenance costs can capture the corresponding gains from improved quality and reputation, expanded demand, and avoided environmental penalties. In online food delivery, the distribution of these gains runs through the delivery process connecting order fulfillment, packaging flows, and consumer experience: delivery governance determines who controls last-mile pricing, who can capture the gains associated with green traceability, and who has an incentive to invest in blockchain, making last-mile authority central to blockchain adoption.

In online food delivery, the platform may control the last mile and charge a separate delivery fee, or the restaurant may retain self-delivery and set the delivery fee \citep{niu2021platform, du2021choice}. A 2023 marketplace agreement between Uber Eats and Domino's illustrates restaurant-provided delivery: customers order through Uber Eats or Postmates, but Domino's franchisee drivers complete the delivery \citep{dominos2023ubereats}. Partnering with a platform allows restaurants to reach consumers without building an in-house ordering system \citep{zhang2019impact}, but the platform controls customer access and allocates order revenue through commissions and service fees, so the value created by delivery may not accrue to the party making the underlying investment \citep{li2025demand, tong2020will}. This governance choice is not merely operational. It determines who prices the last mile, who bears delivery cost, and who can directly monetize demand expansion created by service improvement. If the platform controls the last mile, it can combine commission income with delivery-margin returns; if the restaurant controls delivery, stronger quality effort can expand the order base from which the platform earns commissions and avoids environmental penalties. Delivery governance thus allocates returns from takeout demand and shapes the restaurant's and platform's incentives to invest in complementary activities.

Green delivery therefore connects delivery governance with technology adoption rather than creating a stand-alone environmental issue. Delivery governance determines how residual returns from takeout demand are assigned, shaping quality and reputation incentives and their contribution to blockchain's operating value for the platform. Because blockchain requires ongoing operating and maintenance expenditure, the platform's adoption decision depends on whether it can capture enough of the value created through improved traceability, reputation, demand, and avoided environmental losses. This makes delivery governance the organizational link between green traceability and private investment incentives. Accordingly, we model blockchain as a traceability technology that strengthens the credibility of green-delivery information and reduces the expected penalties associated with unrecovered packaging.

Existing research provides separate pieces of this governance problem. Studies of restaurant-platform contracts examine commission-based revenue allocation and channel conflict \citep{feldman2023managing, chen2022food}; operational studies compare logistics arrangements and service mechanisms \citep{ke2024equilibrium, ma2024cooperate}; regulatory studies examine platform responsibility for delivery externalities \citep{liu2023economic, li2025regulating}; and sustainability research evaluates reusable packaging and its environmental value \citep{bunge2022systematic, camps2021potential}. What remains unclear is how these elements interact: delivery rights determine who captures the dynamic returns to quality and reputation, while commissions, environmental penalties, and operating effectiveness jointly determine delivery fees, profit paths, and the platform's incentive to adopt green traceability technology.

These observations motivate three questions. First, how does delivery authority reallocate the dynamic returns to restaurant quality and platform reputation, and how does this reallocation affect delivery pricing, effort, and intertemporal profit? Second, how do the resulting incentive structures, together with commission design, environmental penalties, and operating effectiveness, determine the platform's operating value from blockchain adoption? Third, when is coordination most valuable, and how can its gains be allocated so that both parties accept the coordinated outcome? To address these questions, we develop a continuous-time Stackelberg differential game with platform-provided and restaurant-provided delivery. The restaurant chooses quality effort, the platform chooses reputation effort, and the delivery provider determines the delivery fee. The platform also decides whether to adopt blockchain, which affects environmental cost exposure and the persistence of delivery-service reputation. We then examine a centralized benchmark and a transfer-payment contract that realigns the parties' incentives.

This paper contributes in three ways. First, it recasts delivery governance as a dynamic allocation of residual claims and shows how delivery control reshapes long-run quality and reputation accumulation rather than only current pricing. Platform-provided delivery strengthens reputation investment, whereas restaurant-provided delivery strengthens quality investment; commission allocation and relative operating effectiveness further determine delivery-fee responses and profit trajectories. Second, it demonstrates how delivery governance defines the boundary of blockchain benefit spillovers. Restaurant-provided delivery allows blockchain-enhanced reputation to activate restaurant quality effort, but this broader operational response need not create the larger private gain for the adopting platform. The relative adoption advantage changes with the source of blockchain value: at low environmental penalty costs, platform-provided delivery better supports appropriation through commission and delivery-margin income; at high penalty costs, restaurant-provided delivery can generate a larger order base and hence greater penalty avoidance for the platform; in the intermediate region, the commission rate determines which mode is more attractive. Third, it shows that centralization corrects pricing and effort distortions and increases the operating value of blockchain. The numerical analysis further identifies where coordination is especially valuable: when blockchain operating costs lie just above decentralized adoption thresholds, where joint decisions enable blockchain adoption. A two-way transfer-payment contract implements the centralized decisions and provides a feasible interval in which both parties benefit.

The remainder of the paper is organized as follows. Section \ref{sec:Literature Review} reviews research on restaurant-platform relationships and delivery governance, sustainable food-delivery packaging, and the game-theoretic methods used to study dynamic channel interaction. Section \ref{sec:Model Description} presents the restaurant-platform setting, state dynamics, demand structure, and profit functions under the two delivery modes. Section \ref{sec:Model Solutions and Analysis} derives the equilibrium decisions, compares the delivery modes, analyzes blockchain adoption, and develops the centralized coordination benchmark. Section \ref{sec:Numerical Experiments} uses numerical experiments to illustrate the dynamic paths, endogenous adoption decisions, profit rankings, comparative-static regions, and centralized outcomes. Section \ref{sec:Summary} summarizes the findings and discusses their theoretical implications, managerial insights, and limitations. Proofs of the main-text propositions and Remark 1 are provided in Appendix \ref{app:proofs}. The multi-platform extension and its proofs are provided in Online Resource 1.

\section{Literature Review}
\label{sec:Literature Review}

\subsection{Restaurant-Platform Relationships and Delivery Governance}

Research on restaurant-platform relationships shows that delivery platforms are neither unambiguously beneficial nor purely extractive. Using queueing and contract models, \citet{feldman2023managing} show that the standard commission contract fails to coordinate the channel because the platform does not internalize the effect of delivery orders on dine-in revenue. \citet{chen2022food} further show that food delivery services may expand demand in some settings but merely alter customer composition in others, so platform participation can reduce restaurant profitability. Complementing these analytical results, empirical studies document heterogeneous effects across restaurant types and customer channels \citep{li2025demand, zhang2019impact}. Together, these studies identify commission design, demand reallocation, and heterogeneous restaurant outcomes as central features of the restaurant-platform relationship.

The allocation of delivery authority adds an operational dimension to this relationship. \citet{niu2021platform} compare platform logistics with restaurant self-logistics and show that the two arrangements generate different pricing incentives and sustainability outcomes. Related mode-choice models compare self-built versus third-party platforms and self-delivery versus platform delivery, identifying conditions under which each governance combination is preferred \citep{du2021choice, du2023o2o}. At the market level, \citet{ke2024equilibrium} demonstrate that delivery prices, driver wages, and order assignment jointly shape food-delivery equilibria. Regulatory studies likewise show that platforms adjust delivery fees and restaurant visibility when wage floors or commission caps change \citep{ji2024balance, li2025regulating}. However, this stream mainly studies static, queueing, or market-equilibrium outcomes and does not explain how delivery authority affects the long-run accumulation of restaurant quality and platform reputation. Our baseline model treats delivery control as a dynamic allocation of residual claims over takeout demand and derives its effects on effort, delivery fees, and intertemporal profits.

\subsection{Sustainability and Reusable Packaging in Food Delivery}

Food-delivery growth has intensified concern about the environmental burden of disposable containers, cutlery, and bags. \citet{liu2020environmental} quantify the packaging waste associated with online food delivery, while \citet{song2018packaging} document the rapid growth and material composition of waste in Chinese cities. Life-cycle evidence indicates that reusable packaging can materially reduce climate impacts when return and recycling rates are sufficiently high \citep{camps2021potential}. Focusing on operations, \citet{becker2024managing} show that demand-return coupling, inventory imbalances, and supplier costs affect restaurant participation. Reviews identify continuing research gaps in environmental, public-health, and social sustainability, as well as restaurant decision-making \citep{bunge2022systematic, chan2025sustainable}. Blockchain-based systems have also been applied to strengthen traceability in food supply chains \citep{casino2021blockchain}. From a broader production perspective, blockchain-enabled supply chain design requires technological implementation to be integrated with operational processes \citep{wang2021designing}. \citet{awasthy2025blockchain} analyze pricing and traceability effort in a buyer-supplier relationship and identify conditions under which blockchain benefits the supply chain despite unequal individual gains. These studies establish the operational importance of packaging sustainability and blockchain adoption incentives. The remaining question concerns how delivery authority shapes dynamic quality and reputation investment and thereby changes the allocation of blockchain value and adoption incentives in restaurant-platform supply chains. Our baseline analysis derives mode-specific blockchain effects and adoption thresholds from commission income, environmental penalties, and reputation persistence; the centralized benchmark then illustrates the additional value of coordinated adoption.

\subsection{Game-Theoretic Methods}

Stackelberg games, introduced by \citet{von2010market}, characterize hierarchical interactions in which a leader chooses its strategy while anticipating a follower's response. As a general service-platform example, \citet{gao2021hotel} use this structure to analyze hotel and online travel agency decisions. In online food delivery, leader-follower models have been used to compare platform logistics with restaurant self-delivery and to examine on-time delivery services with compensation \citep{niu2021platform, du2023implications}. These studies establish the relevance of asymmetric decision rights, but their formulations are largely static and do not capture the accumulation of restaurant quality and platform reputation.

Differential games, formalized by \citet{isaacs1999differential}, describe strategic interactions in which decisions and payoff-relevant states evolve over time \citep{assarzadegan2024stackelberg}. In a general supply-chain setting, \citet{chutani2018dynamic} use a differential game to study cooperative advertising under manufacturer and retailer competition. Within online food delivery, \citet{fan2022online} analyze dynamic platform responsibility and government regulation, while \citet{ma2024cooperate} model cooperation among a restaurant, a delivery platform, and a rider. These studies demonstrate the value of continuous-time analysis, but they do not jointly examine delivery authority, blockchain traceability, and the coevolution of restaurant quality and platform reputation. The present study uses a Stackelberg differential game with two interacting state variables to derive the equilibria under alternative delivery modes, comparative statics, endogenous blockchain thresholds, and centralized benchmark; multi-platform competition is examined in Online Resource 1.

The existing literature has not provided an integrated account of how delivery governance shapes dynamic capability accumulation, green-technology benefit spillovers and appropriation, and the coordination of pricing and effort incentives. Table \ref{tab:1} compares the research scope of this paper with that of closely related studies and summarizes these linked gaps.

\begin{table}[!htbp]
\caption{Comparison with representative restaurant-platform and related channel studies}\label{tab:1}
\centering
\renewcommand{\arraystretch}{1.15}
\small
\setlength{\tabcolsep}{2pt}
\begin{tabular*}{\textwidth}{@{\extracolsep{\fill}}>{\raggedright\arraybackslash}p{0.24\textwidth}ccccc@{}}
\toprule
Study & \begin{tabular}[c]{@{}c@{}}Delivery\\Governance\end{tabular} & \begin{tabular}[c]{@{}c@{}}Pricing\end{tabular} & \begin{tabular}[c]{@{}c@{}}Quality/Service\\Investment\end{tabular} & \begin{tabular}[c]{@{}c@{}}Sustainability/\\Traceability\end{tabular} & \begin{tabular}[c]{@{}c@{}}Dynamic\\Modeling\end{tabular} \\
\midrule
\citet{feldman2023managing} & \checkmark & \checkmark &  &  &  \\
\citet{chen2022food} &  & \checkmark &  &  &  \\
\citet{niu2021platform} & \checkmark & \checkmark &  & \checkmark &  \\
\citet{du2021choice} & \checkmark & \checkmark &  &  &  \\
\citet{he2019evolutionary} &  &  & \checkmark &  & \checkmark \\
\citet{ke2024equilibrium} &  & \checkmark &  &  &  \\
\citet{ma2024cooperate} & \checkmark & \checkmark & \checkmark &  & \checkmark \\
\citet{du2023o2o} & \checkmark & \checkmark & \checkmark &  &  \\
\citet{du2023implications} &  & \checkmark &  &  &  \\
This paper & \checkmark & \checkmark & \checkmark & \checkmark & \checkmark \\
\bottomrule
\end{tabular*}

\end{table}

\section{Model Description}
\label{sec:Model Description}

This section formalizes the baseline restaurant-platform supply chain. The dynamic structure follows continuous-time channel models in which state variables such as quality and goodwill evolve gradually, whereas operational decisions can be adjusted repeatedly over time \citep{chutani2018dynamic, guan2020channel, ma2025agent, gao2021hotel}. In the present setting, the restaurant supplies meals and is responsible for food quality, whereas the online food delivery platform provides digital market access and invests in delivery-service reputation. We consider two delivery modes: platform-provided delivery and restaurant-provided delivery. Blockchain adoption is introduced as a traceability technology that can change environmental cost exposure and the credibility of green-delivery practices.

The notation used in the baseline model is listed in Table \ref{tab:2}.

\begin{table}[!t]
\caption{Notation used in the baseline model}\label{tab:2}
\centering
\renewcommand{\arraystretch}{1.15}
\begin{tabular}{>{\raggedright\arraybackslash}p{0.22\columnwidth}p{0.68\columnwidth}}
\toprule
\textbf{Symbol} & \textbf{Definition} \\
\midrule
$R$ & Restaurant \\
$P$ & Online food delivery platform \\
\midrule
\multicolumn{2}{l}{\textbf{Decision variables}} \\
\midrule
$q(t)$ & Quality effort of the restaurant \\
$s(t)$ & Reputation-building effort of the platform \\
$\kappa$ & Delivery service fee \\
$B$ & Blockchain adoption indicator, where $B=1$ if blockchain is adopted and $B=0$ otherwise \\
\midrule
\multicolumn{2}{l}{\textbf{State and performance variables}} \\
\midrule
$Q(t)$ & Dish quality level of the restaurant \\
$S(t)$ & Service reputation and trustworthiness of the platform \\
$D_R(t), D_P(t)$ & Dine-in and takeout demand\\
$\pi_R(t), \pi_P(t)$ & Instantaneous profits of the restaurant and the platform\\
$V_R, V_P$ & Discounted accumulated profits of the restaurant and the platform\\
\midrule
\multicolumn{2}{l}{\textbf{Parameters}} \\
\midrule
$a_1, a_2$ & Baseline market potentials for takeout and dine-in demand\\
$\alpha$ & Total baseline market potential \\
$\psi$ & Share of potential consumers preferring takeout \\
$b$ & Consumer sensitivity to the meal price \\
$\iota$ & Consumer sensitivity to the delivery fee \\
$k$ & Relative quality effect on dine-in demand \\
$p$ & Meal price \\
$p_0$ & Unit production cost of the restaurant \\
$\kappa_0$ & Unit operating cost of delivery service \\
$\phi$ & Commission rate charged by the platform \\
$\theta_0,\theta_1$ & Packaging recovery rates without and with blockchain \\
$c_0$ & Penalty per unrecovered meal box \\
$c_B$ & Blockchain operating and maintenance cost rate \\
$\rho_1$ & Marginal effectiveness of quality effort on dish quality \\
$\rho_2$ & Marginal effectiveness of reputation-building effort on platform reputation \\
$\delta$ & Natural decay rate of dish quality \\
$\sigma_{\mathrm{Base}}$ & Baseline decay rate of platform reputation \\
$\sigma_{\mathrm{Info}}$ & Additional reputation decay due to information uncertainty without blockchain \\
$r$ & Discount rate \\
\bottomrule
\end{tabular}

\end{table}

\subsection{Channel Setting and Game Structure}

We consider one restaurant and one online food delivery platform over an infinite time horizon $t\in[0,\infty)$. Compared with a static formulation, the dynamic approach captures the accumulation and decay of quality and service reputation, as well as their intertemporal effects on future demand and payoffs. The restaurant is the upstream party that produces the meal and determines product-side quality effort. The platform is the downstream digital intermediary that organizes consumer access, order matching, and, in some delivery structures, the last-mile service.

Two delivery governance structures are examined. In Mode P, the platform provides delivery and therefore controls the delivery fee as well as its own service-reputation effort. In Mode R, the restaurant provides delivery; thus, it bears fulfillment costs, captures last-mile returns, and directly controls the delivery fee. This distinction is important because it determines which party captures the delivery margin and allows us to compare delivery fees and takeout operations across the two modes.

\begin{figure}[!htbp]
\centering
\includegraphics[width=0.7\columnwidth]{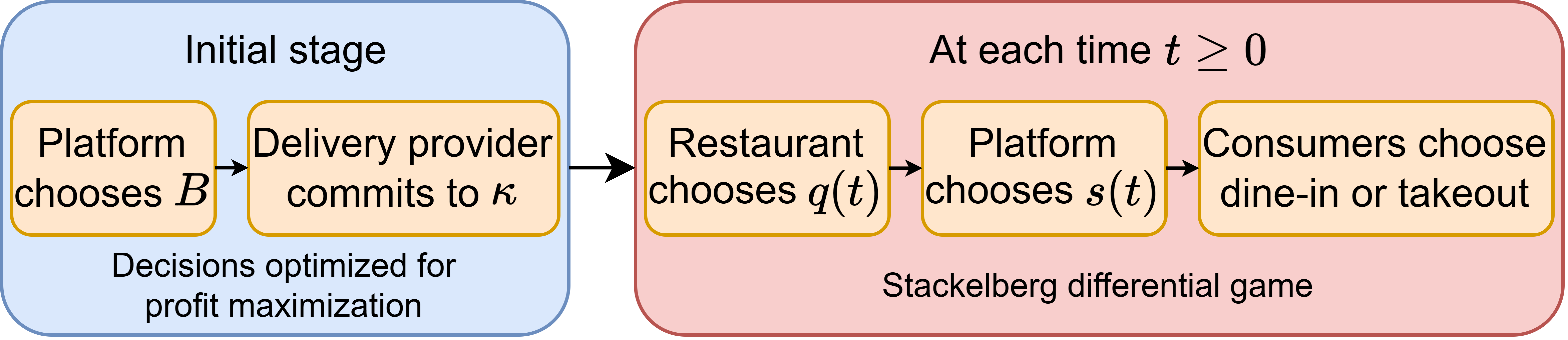}
\caption{Decision sequence of the restaurant-platform game}
\label{fig:1-1}
\end{figure}

Figure \ref{fig:1-1} summarizes the decision sequence. The commission arrangement and blockchain adoption are determined at the initial stage, and the delivery provider commits to the delivery fee. The restaurant and platform then choose their dynamic effort decisions over time.

\subsection{State Dynamics}

Let $Q(t)$ denote the restaurant's dish quality level and $S(t)$ denote the platform's delivery-service reputation. Blockchain is modeled as a traceability technology that reduces reputation decay associated with green-delivery uncertainty. This modeling choice is motivated by evidence that blockchain can improve information integrity and traceability in food supply chains \citep{cole2019blockchain, zhao2019blockchain, behnke2020boundary}. The state equations are
\begin{equation}
Q'(t) = \rho_1 q(t) - \delta Q(t), \qquad Q(0)=0,
\label{eq:1}
\end{equation}
\begin{equation}
S'(t) = \rho_2 s(t) - \sigma_B S(t), \qquad S(0)=0.
\label{eq:2}
\end{equation}
Here $\sigma_B=\sigma_{\mathrm{Base}}+(1-B)\sigma_{\mathrm{Info}}$, where $\sigma_{\mathrm{Base}}>0$ is the baseline decay rate and $\sigma_{\mathrm{Info}}>0$ is the additional decay associated with information uncertainty without blockchain.

Equations \eqref{eq:1} and \eqref{eq:2} capture the cumulative nature of operational capability. The term $\rho_1 q(t)$ indicates that the effects of the restaurant's quality effort extend beyond the current period: the effort gradually builds a stock of dish quality that affects future demand. The decay term $-\delta Q(t)$ reflects the fact that food quality standards, kitchen discipline, and consumers' quality perceptions erode unless the restaurant continues to invest. The platform-side equation has the same logic. The term $\rho_2 s(t)$ captures the accumulation of delivery-service reliability and trust, whereas the decay term $-\sigma_B S(t)$ reflects the loss of reputation through baseline erosion and uncertainty about green-delivery promises or service consistency. Blockchain removes the information-related component, leaving reputation to decay at the baseline rate.

\subsection{Demand Structure}

Takeout demand depends on the menu price, the delivery fee, dish quality, and platform reputation, whereas dine-in demand depends on the menu price and the restaurant's quality level:
\begin{equation}
D_P(t)=a_1-bp-\iota\kappa+Q(t)+S(t),
\label{eq:3}
\end{equation}
\begin{equation}
D_R(t)=a_2-bp+kQ(t),
\label{eq:4}
\end{equation}
where $a_1=\psi\alpha$ and $a_2=(1-\psi)\alpha$. This decomposition captures heterogeneity in consumers' preferences for takeout and dine-in services.

The linear demand specification is standard in differential-game studies of channel coordination and service investment \citep{chutani2018dynamic, guan2020channel}. It is also consistent with food-delivery studies that identify meal price, delivery fees, food quality, and delivery-service reputation as determinants of consumer demand \citep{tong2020will, du2023implications, ke2024equilibrium}. In \eqref{eq:3}, the term $a_1$ represents baseline takeout demand, $-bp$ captures the conventional negative effect of a higher menu price, and $-\iota\kappa$ captures the negative effect of delivery fees on takeout demand. The additive terms $Q(t)$ and $S(t)$ indicate that consumers value both the restaurant's food quality and the platform's service reliability when placing takeout orders. In \eqref{eq:4}, dine-in demand depends on baseline offline demand $a_2$, the menu price, and the restaurant's quality level. The coefficient $k$ allows quality to have a stronger or weaker effect in the dine-in channel than in the takeout channel. Platform reputation does not enter dine-in demand because the platform is not the direct service interface in the restaurant's offline channel.

\subsection{Profit Functions under Two Delivery Modes}

In the baseline model, each takeout order corresponds to one meal box, so $D_P(t)$ also represents the flow of boxes that require recovery. Let $\theta_B$ denote the exogenous packaging recovery rate under technology status $B$, with $0\leq\theta_0<\theta_1\leq1$. The unrecovered fraction $1-\theta_B$ generates an expected environmental penalty of $c_0(1-\theta_B)D_P(t)$, where $c_0$ is the penalty cost per unrecovered meal box. Blockchain improves traceability throughout the recovery process and raises the recovery rate from $\theta_0$ to $\theta_1$. If adopted, it entails operating and maintenance cost at rate $c_B$ for the platform. We assume that the platform retains packaging-recovery compliance responsibility for orders placed through its channel under either delivery mode, including restaurant-provided delivery. This assumption is motivated by studies of platform responsibility and food-delivery packaging sustainability \citep{fan2022online, liu2020environmental}. 

\subsubsection*{Mode P: Platform-Provided Delivery}

In Mode P, the restaurant chooses the quality effort $q(t)$, whereas the platform chooses the delivery fee $\kappa$ and the reputation effort $s(t)$. The instantaneous profits and objective functions are
\begin{equation}
\pi_R(t)=(p-p_0)D_R(t)+(1-\phi)(p-p_0)D_P(t)-\frac{1}{2}q(t)^2,
\label{eq:5}
\end{equation}
\begin{equation}
\pi_P(t)=\big[\phi(p-p_0)+\kappa-\kappa_0-c_0(1-\theta_B)\big]D_P(t)-\frac{1}{2}s(t)^2-Bc_B,
\label{eq:6}
\end{equation}
\begin{equation*}
V_R=\max_{q(t)} \int_0^\infty e^{-rt}\pi_R(t)\,\mathrm{d}t,
\qquad
V_P=\max_{s(t),\kappa} \int_0^\infty e^{-rt}\pi_P(t)\,\mathrm{d}t.
\end{equation*}

For each takeout order, the meal margin $p-p_0$ is divided between the platform and the restaurant in proportions $\phi$ and $1-\phi$, respectively. The restaurant's profit in \eqref{eq:5} therefore contains three parts: the dine-in margin $(p-p_0)D_R(t)$, the restaurant's share of the takeout margin $(1-\phi)(p-p_0)D_P(t)$, and the quadratic quality-investment cost $\frac{1}{2}q(t)^2$. This quadratic specification captures the increasing marginal cost of quality investment and follows established dynamic investment models \citep{kogan2019autonomous, kennedy2021cooperative}. The platform's profit in \eqref{eq:6} comprises commission revenue $\phi(p-p_0)D_P(t)$ and the delivery-fee margin $(\kappa-\kappa_0)D_P(t)$, minus the expected environmental penalty $c_0(1-\theta_B)D_P(t)$, the reputation-investment cost $\frac{1}{2}s(t)^2$, and the blockchain-related cost $Bc_B$ incurred continuously over time. If the platform adopts blockchain, then $B=1$ and it incurs the additional operating and maintenance cost $c_B$; otherwise, $B=0$ and this cost is zero.

\subsubsection*{Mode R: Restaurant-Provided Delivery}

In Mode R, the restaurant chooses both the delivery fee $\kappa$ and the quality effort $q(t)$, whereas the platform chooses the reputation effort $s(t)$. The corresponding profit functions are
\begin{equation}
\pi_R(t)=(p-p_0)D_R(t)+\big[(1-\phi)(p-p_0)+\kappa-\kappa_0\big]D_P(t)-\frac{1}{2}q(t)^2,
\label{eq:7}
\end{equation}
\begin{equation}
\pi_P(t)=\big[\phi(p-p_0)-c_0(1-\theta_B)\big]D_P(t)-\frac{1}{2}s(t)^2-Bc_B,
\label{eq:8}
\end{equation}
\begin{equation*}
V_R=\max_{q(t),\kappa} \int_0^\infty e^{-rt}\pi_R(t)\,\mathrm{d}t,
\qquad
V_P=\max_{s(t)} \int_0^\infty e^{-rt}\pi_P(t)\,\mathrm{d}t.
\end{equation*}

Relative to Mode P, the key difference is the allocation of delivery revenue. In \eqref{eq:7}, the restaurant now receives not only the retained meal margin on takeout sales but also the delivery margin $(\kappa-\kappa_0)D_P(t)$. This change strengthens the restaurant's incentive to use quality investment and delivery pricing jointly. In contrast, the platform's objective in \eqref{eq:8} contains commission revenue and potential environmental penalty exposure but no direct delivery-fee revenue. This asymmetry is precisely what allows the two delivery modes to generate different quality, reputation, and pricing incentives.

To simplify the notation used in the analysis that follows, define 
$\tilde{p}=p-p_0$, $\tilde{c}=c_0(1-\theta_B)$.

\section{Model Solutions and Analysis}
\label{sec:Model Solutions and Analysis}

This section derives the equilibrium solutions under the two decentralized delivery structures and traces how delivery control reallocates operating returns, changes quality and reputation incentives, and shapes blockchain adoption value. For a given blockchain status, the delivery provider first commits to a constant delivery fee, anticipating the subsequent effort equilibrium. Conditional on that fee, the restaurant and the platform choose their dynamic effort strategies simultaneously. This sequence reflects the separation between delivery-pricing commitments and ongoing operational choices in restaurant-platform supply chains \citep{niu2021platform, du2023implications}. Let $V_R(Q,S)$ and $V_P(Q,S)$ denote the restaurant's and the platform's discounted value functions. The Hamilton-Jacobi-Bellman (HJB) equations equate each player's required return on its value function to current profit plus the marginal value generated by changes in dish quality and service reputation. Solving the HJB equations and then optimizing the delivery fee by backward induction yields the equilibrium decisions reported below. Blockchain adoption is treated first as an exogenous technological condition and later as an endogenous choice of the platform.

\subsection{Equilibrium Solutions}

\begin{proposition}[Solution to Mode P]
Assume that $2\iota(r+\sigma_B)^2>\rho_2^2$. Under platform-provided delivery, the equilibrium decisions are
\begin{equation*}
q^P=\rho_1\frac{(1+k-\phi)\tilde{p}}{r+\delta}, \qquad
s^P=\rho_2\frac{\phi\tilde{p}+\kappa^P-\kappa_0-\tilde{c}}{r+\sigma_B},
\end{equation*}
\begin{equation*}
\kappa^P=
\frac{
\begin{gathered}
\rho_1^2(1+k-\phi)\tilde{p}(r+\sigma_B)^2 +\rho_2^2(\phi\tilde{p}-\kappa_0-\tilde{c})(r+\delta)^2\\
+\big[\psi\alpha-bp-\iota(\phi\tilde{p}-\kappa_0-\tilde{c})\big](r+\delta)^2(r+\sigma_B)^2
\end{gathered}
}{
(r+\delta)^2\big[2\iota(r+\sigma_B)^2-\rho_2^2\big]
}.
\end{equation*}
\end{proposition}

\begin{proposition}[Solution to Mode R]
Assume that $2\iota(r+\delta)^2>\rho_1^2$. Under restaurant-provided delivery, the equilibrium decisions are
\begin{equation*}
q^R=\rho_1\frac{(1+k-\phi)\tilde{p}+\kappa^R-\kappa_0}{r+\delta}, \qquad
s^R=\rho_2\frac{\phi\tilde{p}-\tilde{c}}{r+\sigma_B},
\end{equation*}
\begin{equation*}
\kappa^R=
\frac{
\begin{gathered}
\rho_1^2\big[(1+k-\phi)\tilde{p}-\kappa_0\big](r+\sigma_B)^2 +\rho_2^2(\phi\tilde{p}-\tilde{c})(r+\delta)^2\\
+\big\{\psi\alpha-bp-\iota[(1-\phi)\tilde{p}-\kappa_0]\big\}(r+\delta)^2(r+\sigma_B)^2
\end{gathered}
}{
(r+\sigma_B)^2\big[2\iota(r+\delta)^2-\rho_1^2\big]
}.
\end{equation*}
\end{proposition}

Propositions 1 and 2 characterize the equilibrium strategies under Modes P and R, respectively. The delivery provider commits to a constant delivery fee at the initial stage. Given this fee, the state equations are linear and the effort costs are quadratic, so the dynamic operating problem has a linear-quadratic structure. The resulting value functions are linear in $Q$ and $S$, which yields constant equilibrium efforts $q$ and $s$ throughout the time horizon, although the state variables $Q(t)$ and $S(t)$ continue to evolve over time.

The dependence of effort on the delivery fee reflects which party receives the delivery margin. In Mode P, the platform's margin from an additional takeout order is $\phi\tilde{p}+\kappa^P-\kappa_0-\tilde{c}$. The delivery fee therefore changes the platform's marginal return to reputation-enhanced demand, so $s^P$ depends on $\kappa^P$. By contrast, the restaurant receives only the retained meal margin $(1-\phi)\tilde{p}$ from takeout demand and does not receive the delivery margin; hence, $q^P$ is independent of $\kappa^P$. In Mode R, the restaurant receives both the retained meal margin and the delivery margin, so $q^R$ depends on $\kappa^R$. The platform receives only the commission margin net of the expected environmental penalty, making $s^R$ independent of $\kappa^R$.

\subsection{Analysis of Equilibrium Solutions}

To isolate the effect of delivery governance on operational incentives separately from green technology adoption, we first compare the two modes without blockchain ($B=0$).

\begin{proposition}[Comparison between Mode P and Mode R]
Assume that $\delta=\sigma_0$.
\begin{itemize}
\item The equilibrium effort levels satisfy $q^P<q^R$ and $s^P>s^R$.
\item If $\rho_1=\rho_2$, then $\kappa^P>\kappa^R$ when $\phi<\frac{1}{2}+\frac{c_0(1-\theta_0)}{2\tilde{p}}$, whereas $\kappa^P<\kappa^R$ when $\phi>\frac{1}{2}+\frac{c_0(1-\theta_0)}{2\tilde{p}}$.
\end{itemize}
\end{proposition}

The effort ranking follows from the allocation of residual claims on delivery demand. In Mode R, the restaurant receives both its retained meal margin and the delivery margin, so an increase in takeout demand generated by quality effort produces a larger private return and $q^R>q^P$. In Mode P, the platform combines commission income with the delivery margin and therefore captures more of the demand benefit generated by reputation effort, producing $s^P>s^R$. Both parties benefit from demand generated by the other's effort, while delivery-margin returns accrue to the party controlling delivery. In Mode P, the restaurant's quality incentive reflects its retained meal margin; in Mode R, the platform's reputation incentive reflects its commission margin net of environmental penalties. Each mode concentrates investment on the activity whose return is most closely tied to its control over delivery, leaving cross-party effort benefits partially internalized. Neither mode dominates on both effort dimensions.

The delivery-fee comparison reflects the platform's choice between earning margin directly from delivery and earning commission through a larger order volume. When the platform obtains relatively little commission income, it relies more heavily on delivery-fee revenue and sets $\kappa^P>\kappa^R$. When the platform can obtain relatively high commission income from each additional takeout order, expanding order volume becomes more valuable. It therefore has a stronger incentive to reduce the delivery fee, yielding $\kappa^P<\kappa^R$. A larger penalty on unrecovered boxes reduces the platform's net return per order and further increases its reliance on delivery-fee revenue. Decision makers should therefore evaluate the delivery arrangement according to which operational capability requires stronger investment and consider the delivery fee together with the platform's relative reliance on commission and delivery revenue.

\begin{proposition}[Sensitivity analysis]
Define $\lambda=\frac{\rho_1^2}{\iota(r+\delta)^2}<2$, $\mu=\frac{\rho_2^2}{\iota(r+\sigma_0)^2}<2$, 
which can be interpreted as normalized measures of quality-building efficiency and reputation-building efficiency, respectively.

The sensitivity analyses are summarized in Table \ref{tab:3}. ``$+$''/``$-$'' indicate that the corresponding equilibrium decision increases/decreases, while ``$0$'' indicates that the decision is unaffected. When a cell contains an expression, the corresponding sensitivity result has the same sign as that expression.
\end{proposition}

\begin{table}[!htbp]
\caption{Sensitivity analysis results}\label{tab:3}
\centering
\setlength{\tabcolsep}{1.5pt}
\begin{tabular}{ccccccc}
\toprule
 & \multicolumn{3}{c}{Mode P} & \multicolumn{3}{c}{Mode R} \\
 & $\kappa^P$ & $q^P$ & $s^P$ & $\kappa^R$ & $q^R$ & $s^R$ \\
\midrule
$\rho_1$ & $+$ & $+$ & $+$ & $+$ & $+$ & $0$ \\
$\rho_2$ & $+$ & $0$ & $+$ & $+$ & $+$ & $+$ \\
$\phi$ & $-\lambda+\mu-1$ & $-$ & $1-\lambda$ & $1-\lambda+\mu$ & $\mu-1$ & $+$ \\
$c_0$ & $1-\mu$ & $0$ & $-$ & $-$ & $-$ & $-$ \\
$\theta_0$ & $\mu-1$ & $0$ & $+$ & $+$ & $+$ & $+$ \\
\bottomrule
\end{tabular}

\end{table}

Environmental-penalty comparative statics reveal both operational contraction and cost pass-through. An increase in $c_0$ or a decrease in $\theta_0$ raises the expected environmental penalty per takeout order, reducing the platform's net margin and its marginal return to reputation building in both modes; consequently, $s^P$ and $s^R$ decrease. In Mode P, when $\mu<1$, the reputation-building channel is not sufficiently effective to offset the margin loss, so the platform passes part of the environmental cost to consumers through a higher delivery fee. When $\mu>1$, the platform instead lowers the fee to protect order volume. In Mode R, the platform cannot adjust the delivery fee and reduces $s^R$ after its net margin declines. The restaurant responds to the resulting weaker demand by lowering both $\kappa^R$ and $q^R$. Thus, without blockchain, a stronger environmental penalty operates primarily as an additional per-order cost and can suppress operational investment rather than improve traceability.

An increase in the delivery-controlling party's own effort effectiveness raises its delivery fee and effort, while the other party's effort remains unchanged. In Mode R, a higher $\rho_1$ raises the restaurant's delivery fee and quality effort; the platform maintains $s^R$ because its marginal return to reputation is determined by its commission margin net of the environmental penalty. In Mode P, a higher $\rho_2$ raises the platform's delivery fee and reputation effort; the restaurant maintains $q^P$ because its marginal return to quality is determined by its retained meal margins. These responses reinforce the effort asymmetry identified in Proposition 3: restaurant-provided delivery favors quality effort, whereas platform-provided delivery favors reputation effort.

The commission effects show that whether commission allocation stimulates complementary effort depends on the recipient's effectiveness in building quality or reputation. In Mode P, lowering $\phi$ means that the platform cedes a larger share of the takeout meal margin to the restaurant and always raises $q^P$. When $\lambda>1$, the restaurant's quality-building response is sufficiently strong that the platform also increases $s^P$; when $\lambda<1$, the platform's direct margin loss dominates and $s^P$ decreases. In Mode R, raising $\phi$ means that the restaurant cedes a larger share of the takeout meal margin to the platform and always raises $s^R$. When $\mu>1$, the resulting reputation response is sufficiently strong that the restaurant also raises $q^R$ despite retaining a smaller meal margin; when $\mu<1$, the restaurant's margin loss dominates and $q^R$ decreases. The composite delivery-fee responses reflect the joint influence of both effort-effectiveness ratios on the delivery controller's tradeoff between per-order margin and order volume. Overall, whether a profit-allocation adjustment can sustain complementary investment by the party making the concession depends on whether the recipient's investment efficiency is sufficient to justify that concession.

\subsection{Blockchain Adoption}

We next examine how blockchain adoption affects operating decisions and how delivery governance shapes the platform's share of the resulting gains.

Let $\sigma_{\mathrm{Info}}=\nu(r+\sigma_{\mathrm{Base}})$, $\nu>0$, and define
$A_P=\psi\alpha-bp+\iota\lambda(1+k-\phi)\tilde p+\iota(\phi\tilde p-\kappa_0)$, $A_R=\psi\alpha-bp+\iota[(1-\phi)\tilde p-\kappa_0]+\iota\lambda k\tilde p$.

\begin{proposition}[Impact of blockchain adoption]
When blockchain is adopted ($B=1$), the equilibrium decisions change as follows:
\begin{itemize}
\item In Mode P, $q^P|_{B=1}=q^P|_{B=0}$ and $s^P|_{B=1}>s^P|_{B=0}$. Moreover, $\kappa^P|_{B=1}>\kappa^P|_{B=0}$ if $\mu(1+\nu)^2\geq1$ or $c_0<\tilde c_0$, where
\[
\tilde c_0=
\frac{A_P\mu\nu(2+\nu)}
{\iota\left\{(1-\theta_0)\mu\nu(2+\nu)
+(2-\mu)[1-\mu(1+\nu)^2](\theta_1-\theta_0)\right\}}.
\]
\item In Mode R, $\kappa^R|_{B=1}>\kappa^R|_{B=0}$, $q^R|_{B=1}>q^R|_{B=0}$, and $s^R|_{B=1}>s^R|_{B=0}$.
\end{itemize}
\end{proposition}

Blockchain changes the equilibrium through two channels: it lowers the expected penalty by raising packaging recovery from $\theta_0$ to $\theta_1$, and reduces reputation decay from $\sigma_{\mathrm{Base}}+\sigma_{\mathrm{Info}}$ to $\sigma_{\mathrm{Base}}$. In Mode P, these changes increase the platform's return to reputation building, so $s^P$ rises. The restaurant's quality effort remains unchanged because the restaurant does not control delivery and its marginal return to quality depends on neither the recovery rate nor reputation decay. The response of $\kappa^P$ reflects how blockchain adoption changes the platform's ability to profit from takeout operations. When $\mu(1+\nu)^2\geq1$, reputation-building efficiency after adoption is sufficiently high to support a higher delivery fee. When $\mu(1+\nu)^2<1$, improved reputation persistence supports a higher fee, while savings in environmental penalties encourage a lower fee. For $c_0<\tilde c_0$, the reputation effect dominates; for $c_0>\tilde c_0$, the cost-saving effect dominates.

In Mode R, the platform cannot adjust the delivery fee, but reducing the penalty and reputation decay still increases its return to reputation effort, so $s^R$ rises. The resulting improvement in platform reputation expands takeout demand and is transmitted to the restaurant. Because the restaurant controls delivery and captures the delivery margin from the additional demand, it raises both $\kappa^R$ and $q^R$. More persistent green-delivery reputation supports takeout demand at a higher fee, explaining the increase in $\kappa^R$ and the conditional increase in $\kappa^P$.

In Mode P, the restaurant benefits from reputation-supported demand through its retained meal margin, while the platform captures the delivery margin. The restaurant's marginal return to quality therefore remains unchanged after adoption. In Mode R, the restaurant also captures the delivery margin, so the adoption-induced increase in the delivery fee strengthens its quality incentive. This additional return allows blockchain's operational benefits to extend to both parties' efforts.

Define the platform's operating-value gains from blockchain adoption in Modes P and R, before accounting for $c_B$, as
\[
\Delta V_P=V_P^P|_{B=1}-V_P^P|_{B=0},\qquad
\Delta V_R=V_P^R|_{B=1}-V_P^R|_{B=0}.
\]
Substitution of \(\kappa^P\) and \(\kappa^R\) and simplification gives
\begin{equation*}
\Delta V_P
=\frac{1}{2r\iota}
\left\{
\frac{\big[A_P-\iota c_0(1-\theta_1)\big]^2}
{\displaystyle 2-\mu(1+\nu)^2}
-\frac{\big[A_P-\iota c_0(1-\theta_0)\big]^2}{2-\mu}
\right\},
\end{equation*}
\begin{equation*}
\Delta V_R
=\frac{1}{2r(2-\lambda)}
\left\{\begin{gathered}
2c_0(\theta_1-\theta_0)A_R\\
+\iota\lambda\mu
\left[
(1+\nu)^2\big[\phi\tilde p-c_0(1-\theta_1)\big]^2
-\big[\phi\tilde p-c_0(1-\theta_0)\big]^2
\right]
\end{gathered}\right\},
\end{equation*}

In Mode $M\in\{P,R\}$, the platform adopts blockchain if and only if $c_B<r\Delta V_M$. Mode P has a stronger adoption incentive than Mode R if and only if $\Delta V_P>\Delta V_R$.

The operating-value gain $\Delta V_M$ determines whether the platform can cover the cost of blockchain adoption. Because the present value of the constant operating and maintenance cost is $c_B/r$, adoption is profitable precisely when $c_B<r\Delta V_M$. Comparing $\Delta V_P$ with $\Delta V_R$ therefore shows which allocation of delivery rights allows the platform to appropriate more of the operating gain generated by traceability. The relative adoption advantage is jointly determined by pricing authority, commission income, penalty avoidance, reputation persistence, and the resulting effort responses in the two modes.

The adoption threshold provides policymakers with a clear path for coordinating environmental regulation and implementation support. A combined penalty-and-subsidy policy can influence both sides of the platform's adoption decision. Increasing the administrative penalty for unrecovered meal boxes, represented by a higher $c_0$, raises the cost of operating without blockchain, while subsidies or tax credits reduce the operating and maintenance cost of blockchain, represented by a lower $c_B$. Together, these measures increase the relative economic attractiveness of blockchain and help the platform cross the adoption threshold.

To compare the platform's blockchain-induced operating-value gains across the two delivery modes, we consider the limiting case $\rho_1\to0$ and assume that the reduction in the proportion of unrecovered packaging achieved through blockchain is not overly small.

\begin{proposition}[Comparison of blockchain operating-value gains]
Suppose that $\rho_1\to0$ and $1-\theta_1\leq(1-\theta_0)\frac{2-\mu(1+\nu)^2}{2-\mu}$.
The thresholds $c_0^*$, $\underline c_0$, and $\overline c_0$ are defined in the proof of Proposition 6 in Appendix \ref{app:proofs}.
\begin{enumerate}
\item There exists a threshold $c_0^*$ such that $\Delta V_P>\Delta V_R$ when $c_0<c_0^*$, whereas $\Delta V_P<\Delta V_R$ when $c_0>c_0^*$.
\item When $\underline c_0<c_0<\overline c_0$, there exists a threshold $\phi^*$ such that $\Delta V_P<\Delta V_R$ when $\phi<\phi^*$, whereas $\Delta V_P>\Delta V_R$ when $\phi>\phi^*$.
\end{enumerate}
\end{proposition}

A higher commission increases the value that the platform can appropriate when it also controls delivery, shifting the advantage toward Mode P. A higher environmental penalty works in the opposite direction: reducing losses from unrecovered boxes becomes more valuable and shifts the advantage toward Mode R. The resulting comparison has three economically distinct regions. When the environmental penalty cost is low, avoided-penalty savings are limited and the main source of blockchain value is reputation-supported demand; Mode P is then more attractive because the platform captures both commission and delivery-margin returns and controls the delivery fee. When the penalty cost is high, avoided penalties dominate the comparison; in Mode R, restaurant-controlled delivery pricing shapes the order base over which improved packaging recovery reduces the platform's penalty burden, even though the restaurant retains the delivery margin. Between these extremes, the commission rate determines the relative advantage: a high commission favors Mode P by increasing the platform's return from commission and delivery operations, whereas a low commission favors Mode R because the restaurant retains a larger meal margin, supporting lower delivery fees and expanding the order base that generates platform commissions and penalty savings. Thus, delivery governance determines the transmission and private appropriation of blockchain value, while the environmental penalty and commission jointly determine the platform's adoption preference.

\subsection{Centralization and System Coordination}
\label{sec:Centralization and System Coordination}

Decentralized delivery governance leaves delivery-pricing authority, effort returns, and blockchain value distributed across the two parties. The resulting separation limits the transmission of blockchain benefits in addition to creating pricing and effort distortions. Coordination mechanisms can align operational decisions with environmental improvement incentives across supply-chain members \citep{jaber2013supply}. This subsection therefore uses centralization as a benchmark for coordinating delivery pricing and effort investment while internalizing the gains from green traceability, and then shows how transfers can allocate the resulting surplus.

Mode C serves as the integrated-system benchmark. Centralized decision-making is a standard benchmark in channel-coordination analyses because it internalizes cross-party demand and effort effects \citep{guan2020channel, ma2024cooperate}. The restaurant and the platform act as a unified decision maker, first committing to a constant delivery fee and then jointly choosing the restaurant's quality effort and the platform's reputation effort to maximize total system profit:
\begin{equation}
\pi_C(t) = \big[p-p_0+\kappa-\kappa_0-c_0(1-\theta_B)\big]D_P(t)+(p-p_0)D_R(t)-\frac{1}{2}q(t)^2-\frac{1}{2}s(t)^2-Bc_B,
\label{eq:9}
\end{equation}
\begin{equation*}
V_C=\max_{q(t),s(t),\kappa}\int_0^\infty e^{-rt}\pi_C(t)\,\mathrm{d}t.
\end{equation*}

Equation \eqref{eq:9} aggregates the profits that were previously split between the two parties. The integrated system captures the full meal margin on dine-in demand and the full net margin from takeout demand, less the two effort costs and any blockchain operating cost. By integrating both parties' payoffs into a single objective, the model internalizes the system-wide consequences of the delivery arrangement, delivery pricing, and quality and reputation efforts. It thereby removes the incentive conflicts created when these decisions are allocated between independent parties and provides the natural first-best benchmark for the decentralized cases.

\begin{proposition}[Solution to Mode C]
Assume that
\[
2\iota(r+\delta)^2(r+\sigma_B)^2>
\rho_1^2(r+\sigma_B)^2+\rho_2^2(r+\delta)^2.
\]
Under centralized decision-making, the equilibrium decisions are
\begin{equation*}
q^C=\rho_1\frac{(1+k)\tilde{p}+\kappa^C-\kappa_0-\tilde{c}}{r+\delta}, \qquad
s^C=\rho_2\frac{\tilde{p}+\kappa^C-\kappa_0-\tilde{c}}{r+\sigma_B},
\end{equation*}
\begin{equation*}
\kappa^C=
\frac{
\begin{gathered}
\rho_1^2\big[(1+k)\tilde{p}-\kappa_0-\tilde{c}\big](r+\sigma_B)^2 + \rho_2^2(\tilde{p}-\kappa_0-\tilde{c})(r+\delta)^2\\
+\big[\psi\alpha-bp-\iota(\tilde{p}-\kappa_0-\tilde{c})\big](r+\delta)^2(r+\sigma_B)^2
\end{gathered}
}{
2\iota(r+\delta)^2(r+\sigma_B)^2-\rho_1^2(r+\sigma_B)^2-\rho_2^2(r+\delta)^2
}.
\end{equation*}
\end{proposition}

\begin{proposition}[Comparison between Mode C and Modes P/R]
Assume that $\rho_1=\rho_2=\rho$ and $\delta=\sigma_B$. Then the following sufficient conditions hold:
\begin{itemize}
\item $\kappa^C<\kappa^P$ when 
$
\rho\leq
\sqrt{
\frac{2\tilde{p}\,\iota^2(r+\delta)^2(1-\phi)}
{\psi\alpha-bp+(3+k-2\phi)\iota\tilde{p}-\iota(\tilde{c}+\kappa_0)}
}
$, 
and $\kappa^C<\kappa^R$ when 
$
\rho\leq
\sqrt{
\frac{2\iota^2(r+\delta)^2(\phi\tilde{p}-\tilde{c})}
{\psi\alpha-bp+(1+k+2\phi)\iota\tilde{p}-\iota(3\tilde{c}+\kappa_0)}
}
$.
\item $q^C>\max\{q^R,q^P\}$ when 
$
\psi\alpha-bp\geq
\iota\big[(4\phi-1)\tilde{p}+\kappa_0-3\tilde{c}\big]^+
$, 
and $s^C>\max\{s^R,s^P\}$ when 
$
\psi\alpha-bp\geq
\iota\big[(3-4\phi)\tilde{p}+\tilde{c}+\kappa_0\big]^+
$.
\end{itemize}
\end{proposition}

The delivery-fee comparison captures the double-marginalization distortion created by fragmented pricing. In either decentralized mode, the party controlling delivery uses $\kappa$ to increase its own margin but does not internalize the full reduction in channel demand caused by a higher fee. Mode C instead evaluates the delivery fee against the total margin earned by the integrated system. When $\rho$ satisfies the stated upper bounds, this system-wide pricing incentive dominates the interaction between effort productivity and pricing, leading Mode C to set a lower delivery fee and expand takeout demand.

The effort comparison reflects the internalization of positive investment externalities. Restaurant quality effort expands both dine-in and takeout demand, while platform reputation effort expands takeout demand. Under decentralization, each party bears the full cost of its own effort but captures only part of the resulting demand gain, which creates an incentive to free ride on the other party's investment. Mode C captures the complete demand return from both efforts. When baseline takeout demand satisfies the stated conditions, the additional internalized return raises both effort levels, yielding $q^C>\max\{q^P,q^R\}$ and $s^C>\max\{s^P,s^R\}$.

The value of centralization therefore comes from correcting both the delivery-pricing distortion and the misallocation of effort. Under the proposition's conditions, fragmented governance combines a higher delivery fee with weaker quality and reputation investment, whereas the integrated objective supports a lower fee and stronger operational capabilities.

Let the centralized system's operating-value gain from blockchain adoption before accounting for $c_B$ be
\[
\Delta V_C=V_C|_{B=1}-V_C|_{B=0}.
\]
Substitution of $\kappa^C$ and simplification gives
\begin{equation*}
\Delta V_C
=\frac{1}{2r\iota}
\left\{
\frac{\big[A_C-\iota c_0(1-\theta_1)\big]^2}
{\displaystyle 2-\lambda-\mu(1+\nu)^2}
-\frac{\big[A_C-\iota c_0(1-\theta_0)\big]^2}
{2-\lambda-\mu}
\right\},
\end{equation*}
where $A_C=\psi\alpha-bp+\iota(\tilde p-\kappa_0)+\iota\lambda k\tilde p$.

\begin{proposition}[Centralization versus the decentralized modes]
Centralization generates a larger operating-value gain from blockchain adoption than either decentralized delivery mode:
\[
\Delta V_C>\max\{\Delta V_P,\Delta V_R\}.
\]
\end{proposition}

Centralization internalizes the returns from improved packaging recovery, reputation persistence, and the delivery-pricing response within a single objective. Under decentralization, separate decision-making and the allocation of operating returns reduce the platform's ability to capture these gains, yielding a weaker adoption incentive than that of the integrated system. Blockchain adoption may therefore be profitable for the system even when it is not profitable for the platform under either decentralized mode. Accordingly, we introduce a transfer-payment contract that implements the centralized outcome while allocating system profit between the restaurant and the platform.

Consequently, for blockchain operating costs in the nonempty interval $r\max\{\Delta V_P,\Delta V_R\}<c_B<r\Delta V_C$, the centralized system adopts blockchain, whereas the platform does not adopt it under either decentralized delivery mode.

\begin{proposition}[System coordination via transfer payment]
To implement the centralized outcome and allocate profit between the restaurant and the platform in the ratio $(1-\phi):\phi$, consider the following two-way revenue- and cost-sharing contract.
\begin{itemize}
\item For Mode P, the platform transfers to the restaurant 
$
(1-\phi)(\kappa-\kappa_0)D_P(t)+\phi q(t)^2/2
$, 
whereas the restaurant transfers to the platform 
$
\phi\tilde{p}D_R(t)+(1-\phi)s(t)^2/2+(1-\phi)\tilde cD_P(t)
$.
\item For Mode R, the platform transfers to the restaurant 
$
\phi q(t)^2/2
$, 
whereas the restaurant transfers to the platform 
$
\phi\tilde{p}D_R(t)+\phi(\kappa-\kappa_0)D_P(t)+(1-\phi)s(t)^2/2+(1-\phi)\tilde cD_P(t)
$.
\item If blockchain is adopted, the restaurant additionally makes the net transfer 
$
(1-\phi)c_B
$
to the platform.
\end{itemize}
\end{proposition}

The transfers make the restaurant's instantaneous payoff $(1-\phi)\pi_C$ and the platform's payoff $\phi\pi_C$. Both parties therefore maximize a positive share of the same system objective and choose the centralized $\kappa$, $q$, $s$, and $B$. This contract structure aligns both parties' objectives with total system profit: sharing delivery and meal-margin returns corrects the delivery-pricing distortion, while proportional sharing of revenues and effort costs aligns incentives for quality and reputation investment. The blockchain-contingent transfer assigns the restaurant its $(1-\phi)$ share of $c_B$. Recovery-related savings are already reflected in the shared environmental penalty $\tilde cD_P(t)$. Sharing both the cost and the resulting operating gain aligns private blockchain adoption with the centralized decision.

\begin{remark}
There exist $0<\underline{\phi}<\overline{\phi}<1$ such that, for any $\phi^*\in(\underline{\phi},\overline{\phi})$, $(1-\phi^*)V_C>V_R^M$ and $\phi^*V_C>V_P^M$, where $M \in \{P,R\}$. Both parties therefore earn more than under the decentralized outside option and are willing to accept the coordinating contract. The feasible interval characterizes the individually rational surplus-sharing range.
\end{remark}

The feasible interval provides bargaining space for the restaurant and platform to divide the additional surplus created by coordinated pricing, effort, and traceability without changing the centralized decisions. It also shows that coordinated green investment can create a Pareto improvement rather than merely redistribute existing profit.

\section{Numerical Experiments}
\label{sec:Numerical Experiments}

This section uses numerical experiments to illustrate the analytical findings and the platform's endogenous blockchain adoption decisions. Figures~2--10 were generated using MATLAB R2024a. The parameter settings draw on studies of restaurant-platform supply chains and related fields, supplemented by standard modeling assumptions \citep{niu2021platform, fan2022online, ma2024cooperate}. Unless otherwise stated, the benchmark parameters are
$\alpha=120$, $\psi=0.60$, $b=1.00$, $\iota=8.00$, $k=1.20$,
$p=22.00$, $p_0=10.00$, $\kappa_0=2.50$, $\phi=0.50$,
$\theta_0=0.20$, $\theta_1=0.90$, $c_0=4.00$, $c_B=110.00$, $\rho_1=0.10$,
$\rho_2=0.25$, $\delta=0.20$, $\sigma_{\mathrm{Base}}=0.05$, $\sigma_{\mathrm{Info}}=0.25$, and $r=0.08$.
Let $V_{\mathrm{total}}^M$ denote net total discounted profit in Mode $M\in\{P,R,C\}$, including blockchain operating costs. For Modes P and R, it is the sum of the restaurant's and platform's net discounted profits; for Mode C, it is the integrated system's net discounted profit.

We first compare quality, reputation, and profit trajectories across the two delivery modes, followed by operational decisions as the commission rate varies. We then examine delivery-mode preferences and total-profit differences, net gains from blockchain adoption and adoption regions, and delivery-fee sensitivities. Finally, we compare centralized and decentralized outcomes and assess the scope for cooperation through the maximum affordable coordination cost.

Under the endogenous adoption decision, the platform adopts blockchain in both delivery modes because the operating-value gain from adoption exceeds its discounted operating and maintenance cost. The optimal decisions are $q^P=7.2857$, $s^P=12.0999$, and $\kappa^P=3.1919$ in Mode P, and $q^R=7.4052$, $s^R=10.7692$, and $\kappa^R=2.8347$ in Mode R.

\begin{figure}[!htbp]
\centering
\begin{minipage}{0.48\columnwidth}
\centering
\includegraphics[width=\linewidth]{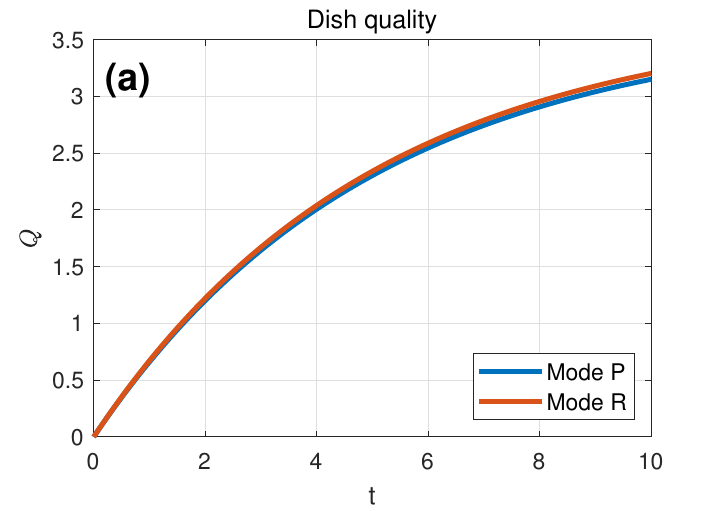}
\end{minipage}
\begin{minipage}{0.48\columnwidth}
\centering
\includegraphics[width=\linewidth]{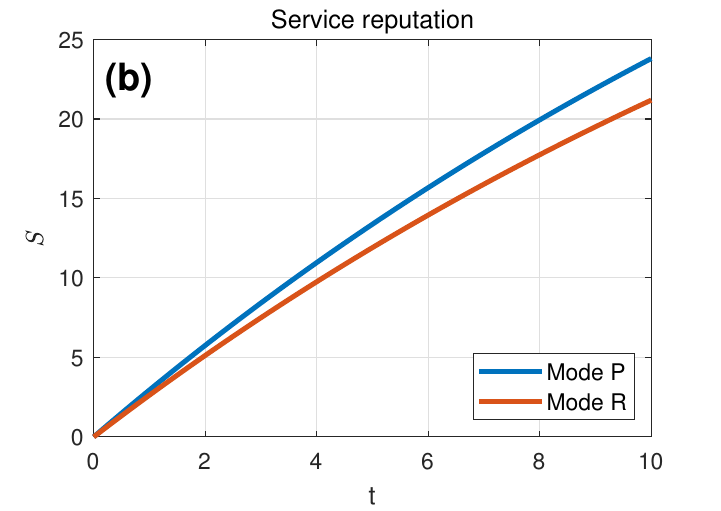}
\end{minipage}
\caption{State variables under the endogenous adoption decisions}
\label{fig:2-1}
\end{figure}

Figure \ref{fig:2-1} plots the state-variable trajectories, which show distinct accumulation patterns. In panel (a), dish quality rises at a decreasing rate because the natural decay of dish quality becomes larger as the quality stock accumulates. The higher Mode R path follows from $q^R>q^P$, since the restaurant captures the delivery-margin return from quality-enhanced demand. Similarly, service reputation in panel (b) rises at a decreasing rate toward a finite steady state as reputation accumulation gradually balances decay. The steeper Mode P path follows from $s^P>s^R$, since the platform captures the delivery-margin return from reputation-enhanced demand. Thus, delivery governance changes which operational capability accumulates faster: restaurant-provided delivery favors dish quality, whereas platform-provided delivery favors service reputation.

\begin{figure}[!htbp]
\centering
\begin{minipage}{0.48\columnwidth}
\centering
\includegraphics[width=\linewidth]{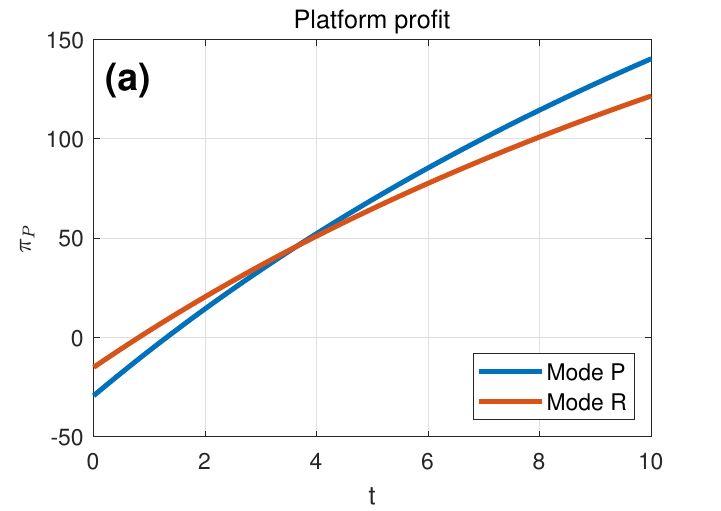}
\end{minipage}
\begin{minipage}{0.48\columnwidth}
\centering
\includegraphics[width=\linewidth]{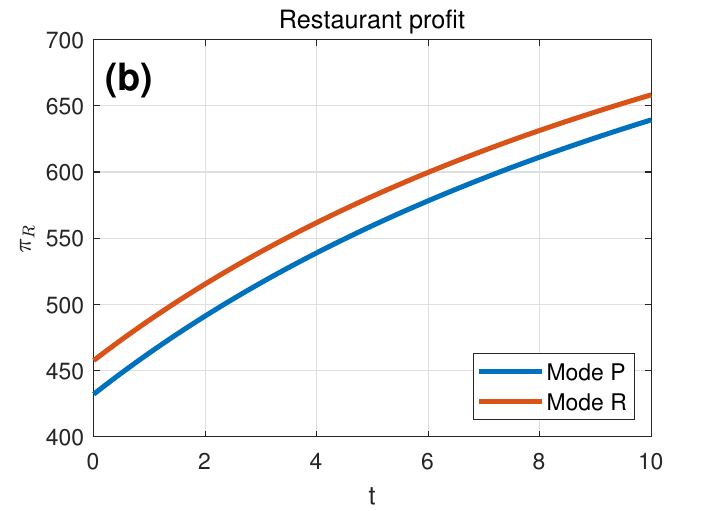}
\end{minipage}
\caption{Instantaneous profits under the endogenous adoption decisions}
\label{fig:3-1}
\end{figure}

Building on the effort ordering established in Proposition 3, Figure \ref{fig:3-1} plots the resulting instantaneous profit paths. In panel (a), both platform-profit paths are initially negative because reputation effort and blockchain costs are incurred before accumulated quality and reputation generate sufficient demand. Mode R preserves higher initial profitability by maintaining a lower level of reputation investment. By contrast, Mode P incurs a larger initial loss because of its stronger reputation investment, but its profit subsequently grows faster and exceeds that in Mode R. In panel (b), restaurant profit increases from the outset and remains higher in Mode R because the restaurant receives the delivery margin and sustains a stronger quality path.

The commission-rate experiment allows the platform's blockchain decision to adjust endogenously. In Mode P, the platform does not adopt blockchain when the commission rate is relatively low but switches to adoption as the commission rate increases. In Mode R, the pattern is reversed: the platform adopts blockchain at relatively low commission rates but switches to non-adoption when the commission rate becomes relatively high.

\begin{figure}[!htbp]
\centering
\begin{minipage}{0.32\columnwidth}
\centering
\includegraphics[width=\linewidth]{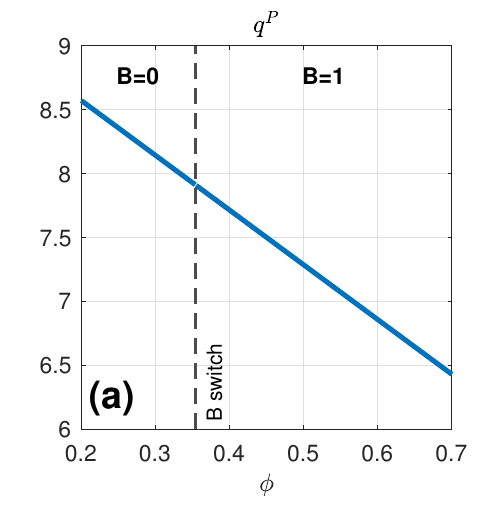}
\end{minipage}
\begin{minipage}{0.32\columnwidth}
\centering
\includegraphics[width=\linewidth]{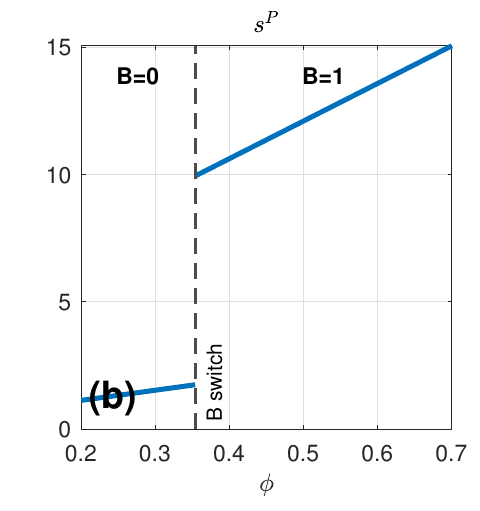}
\end{minipage}
\begin{minipage}{0.32\columnwidth}
\centering
\includegraphics[width=\linewidth]{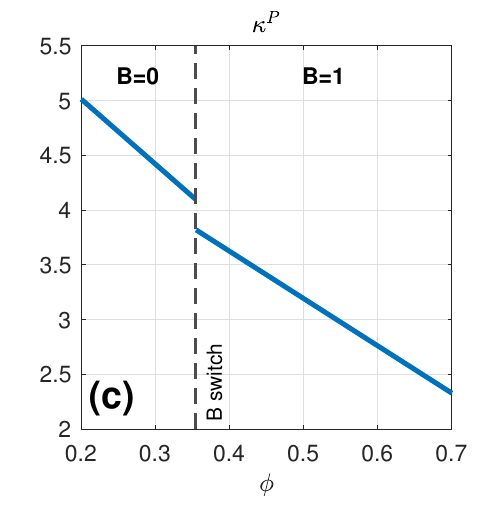}
\end{minipage}
\caption{Mode P decisions as the commission rate varies}
\label{fig:4-1}
\end{figure}

\begin{figure}[!htbp]
\centering
\begin{minipage}{0.32\columnwidth}
\centering
\includegraphics[width=\linewidth]{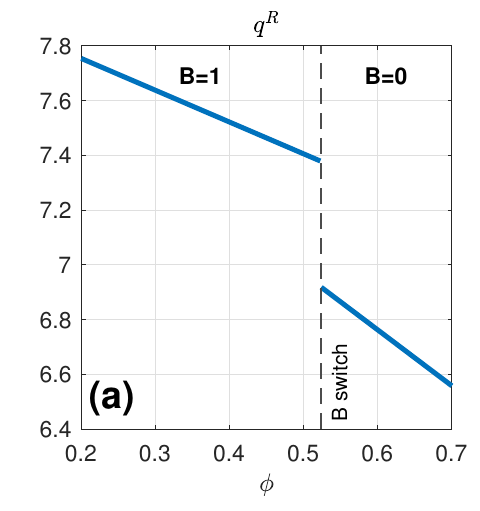}
\end{minipage}
\begin{minipage}{0.32\columnwidth}
\centering
\includegraphics[width=\linewidth]{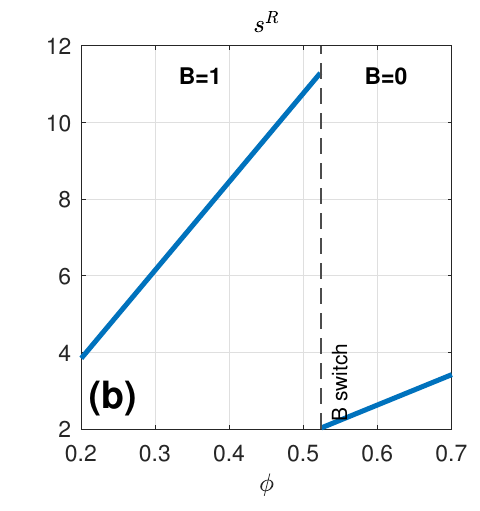}
\end{minipage}
\begin{minipage}{0.32\columnwidth}
\centering
\includegraphics[width=\linewidth]{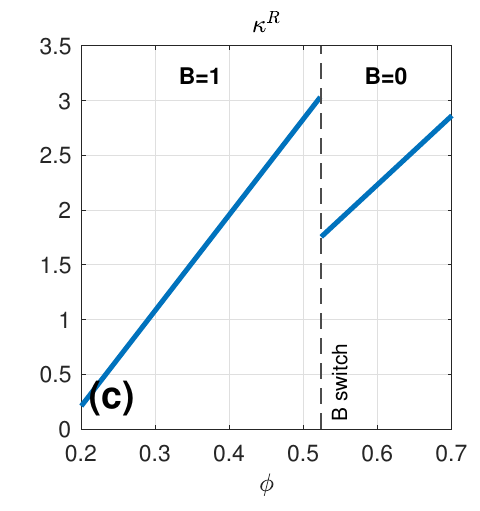}
\end{minipage}
\caption{Mode R decisions as the commission rate varies}
\label{fig:5-1}
\end{figure}

Figures \ref{fig:4-1} and \ref{fig:5-1} show that a higher commission lowers restaurant quality effort and raises platform reputation effort in both modes, while the delivery fee decreases in Mode P and increases in Mode R. Across the panels, blockchain raises reputation effort in both modes, leaves $q^P$ unchanged, and increases $q^R$ and $\kappa^R$. The jumps at the switching points reflect discrete changes in the endogenous adoption decision. In both modes, the implied response of $s$ to $\kappa$ is markedly steeper with blockchain than without it. By reducing the decay rate of reputation, blockchain makes the reputation generated by current effort more persistent, so the marginal return to reputation effort responds more strongly to changes in pricing-supported demand. In Mode P, this relationship is direct because $s^P$ depends on $\kappa^P$; in Mode R, it arises indirectly because $s^R$ and $\kappa^R$ respond jointly to commission-induced demand changes. The main exception is $\kappa^P$, which shifts downward after adoption. The relatively low $\rho_2$ limits the support that persistent reputation provides to demand and profit, whereas the relatively high $c_0$ allows blockchain to improve platform profit substantially by reducing the expected per-order penalty. The platform can therefore lower $\kappa^P$ to retain price-sensitive consumers without relying on a high delivery fee to preserve profit.

\begin{figure}[!htbp]
\centering
\includegraphics[width=0.48\linewidth]{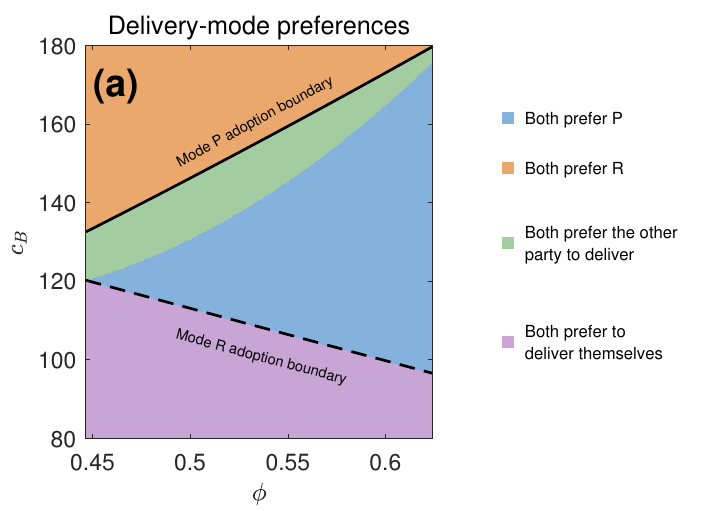}
\includegraphics[width=0.48\linewidth]{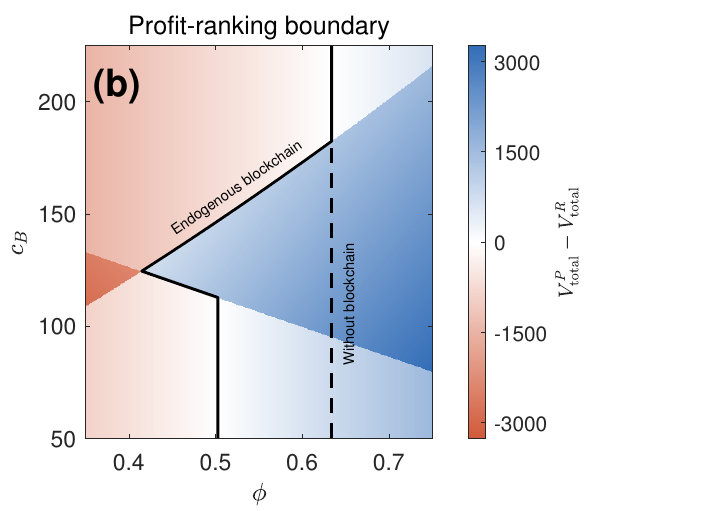}
\caption{Delivery-mode preferences and total-profit differences under endogenous blockchain adoption}
\label{fig:6-1}
\end{figure}

Figure \ref{fig:6-1}(a) shows how blockchain adoption shapes agreement and conflict over delivery responsibility. When blockchain is adopted in Mode R, both parties prefer to deliver themselves: the restaurant favors Mode R to capture the delivery margin and the benefits of platform reputation investment, while the platform favors Mode P to combine commission income with delivery returns. When only Mode P adopts blockchain, preferences initially align in favor of platform delivery, as the platform earns a sufficient return on adoption and the restaurant benefits from stronger reputation-supported demand. As blockchain operating costs increase, the platform's net adoption benefit diminishes, and its preference shifts toward restaurant delivery. The restaurant continues to favor platform delivery because it receives the demand benefits while the platform bears the technology cost, creating a conflict in which both parties prefer the other to deliver. When neither mode adopts blockchain, preferences align again, this time in favor of restaurant delivery. Technology costs therefore affect both the preferred delivery arrangement and the distribution of gains needed to sustain agreement between the parties.

Panel (b) shows how the commission rate and blockchain operating cost shape the total-profit comparison between the two delivery modes. Without blockchain, a higher commission rate favors Mode P in terms of total profit, as the platform captures a larger share of the meal margin alongside its delivery returns. At lower blockchain operating costs, endogenous adoption extends Mode P's total-profit advantage to lower commission rates. Blockchain improves reputation persistence and reduces unrecovered-packaging penalties, allowing platform delivery to generate greater operating returns even with a smaller commission share. This result indicates that platform delivery can remain attractive when commission income is relatively limited, provided that the operating cost of blockchain is sufficiently contained.

\begin{figure}[!htbp]
\centering
\begin{minipage}{0.48\textwidth}
\centering
\includegraphics[width=\linewidth]{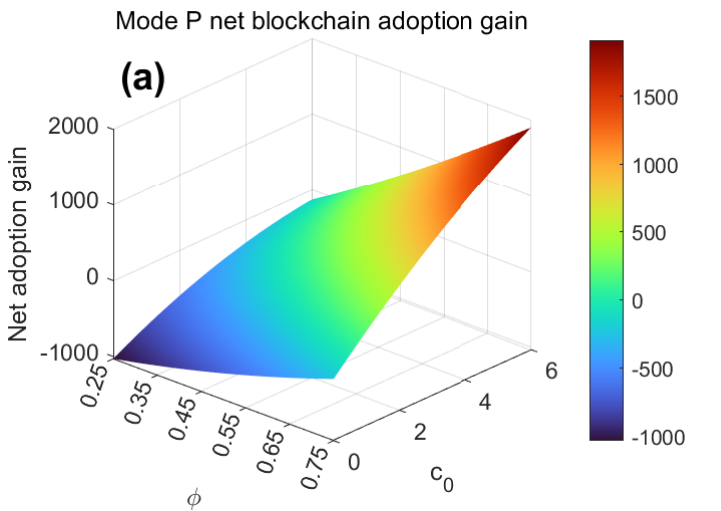}
\end{minipage}
\begin{minipage}{0.48\textwidth}
\centering
\includegraphics[width=\linewidth]{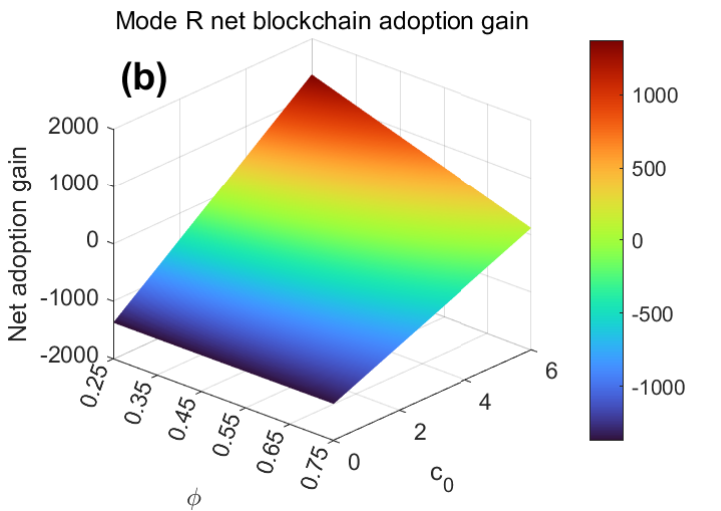}
\end{minipage}
\caption{Net discounted gains from blockchain adoption}
\label{fig:7-1}
\end{figure}

Figure \ref{fig:7-1} plots the platform's net discounted gains from blockchain adoption, after deducting operating and maintenance costs, as $\phi$ and $c_0$ vary. A positive net gain makes blockchain adoption profitable for the platform. In Mode P, the gain is higher when both the commission rate and the penalty cost per unrecovered meal box are relatively high. In Mode R, the gain is higher when the penalty cost is relatively high and the commission rate is relatively low. The contrast reflects how delivery authority changes the platform's reliance on commission income, delivery margin, and penalty avoidance.

\begin{figure}[!htbp]
\centering
\includegraphics[width=0.5\linewidth]{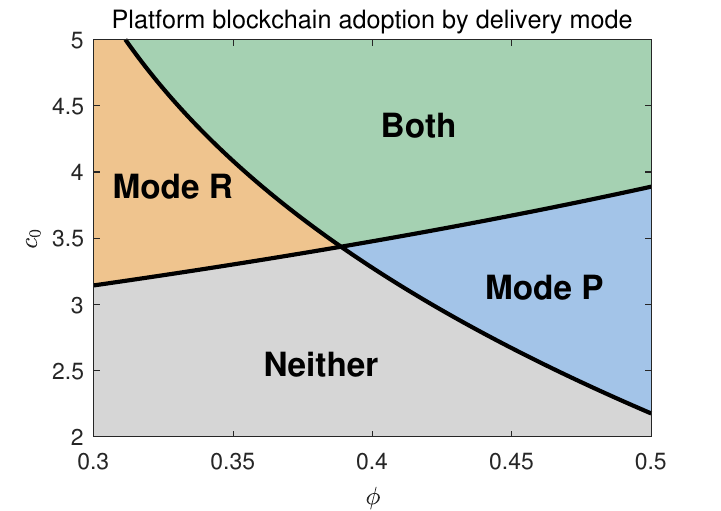}
\caption{Platform blockchain adoption regions by delivery mode in the $(\phi,c_0)$ plane}
\label{fig:8-1}
\end{figure}

Figure \ref{fig:8-1} delineates the platform's endogenous blockchain adoption regions in the $(\phi,c_0)$ parameter space. When $c_0$ is relatively low, the platform adopts blockchain in neither mode because the operating gain is insufficient to cover its cost. When $c_0$ is relatively high, the platform adopts in both modes because reducing the expected penalty on unrecovered meal boxes generates a sufficiently large benefit. At intermediate levels of $c_0$, however, the two delivery modes produce different adoption preferences: the platform adopts in Mode P when $\phi$ is relatively high, but adopts in Mode R when $\phi$ is relatively low. In Mode P, the platform controls delivery pricing and receives the commission, so a higher $\phi$ allows it to capture more of the demand value supported by blockchain-enabled reputation and makes adoption more attractive. In Mode R, a lower $\phi$ leaves the restaurant a larger share of the meal margin, strengthening its incentives to improve quality and support takeout demand. Because the platform bears the penalty on unrecovered meal boxes but does not receive the delivery margin, reducing this expected penalty across the resulting order base generates a larger private adoption gain. Thus, when the penalty cost is neither very low nor very high, blockchain adoption should be evaluated jointly with commission design and delivery governance. A higher commission can support adoption when the platform controls delivery but can weaken the restaurant-side incentives that sustain adoption value when the restaurant controls delivery.

\begin{figure}[!htbp]
\centering
\begin{minipage}{0.48\columnwidth}
\centering
\includegraphics[width=\linewidth]{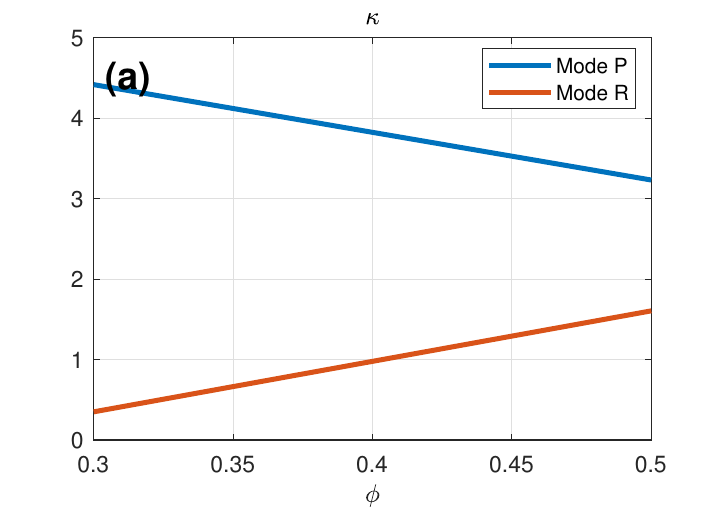}
\end{minipage}
\begin{minipage}{0.48\columnwidth}
\centering
\includegraphics[width=\linewidth]{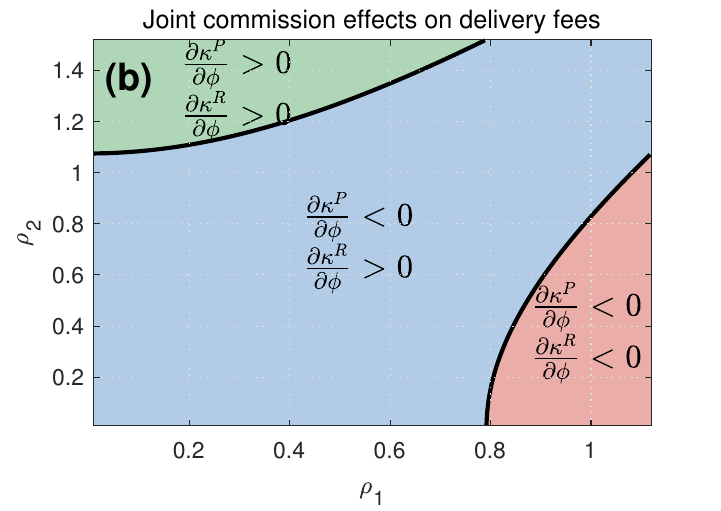}
\end{minipage}
\caption{Commission effects on delivery fees}
\label{fig:9-1}
\end{figure}

Figure \ref{fig:9-1} illustrates how the commission rate affects delivery fees and relates the results to the sensitivity analysis in Table \ref{tab:3}. Panel (a) shows that $\kappa^P$ decreases with the commission rate, whereas $\kappa^R$ increases. In Mode P, a higher commission weakens the restaurant's quality incentive but gives the platform a larger return from additional orders. The platform therefore lowers its delivery fee to preserve takeout demand and the associated commission revenue as quality-supported demand declines. In Mode R, a higher commission reduces the restaurant's retained meal margin while inducing the platform to exert greater reputation effort. The restaurant raises its delivery fee to replace part of the lost meal margin, with stronger platform reputation supporting demand at the higher fee, thereby producing the upward $\kappa^R$ path. Panel (b) shows how the sensitivities of $\kappa^P$ and $\kappa^R$ to the commission rate vary across different values of $\rho_1$ and $\rho_2$. When $\rho_1$ is relatively high and $\rho_2$ is relatively low, both sensitivities are negative. In the intermediate region, the sensitivity of $\kappa^P$ is negative, whereas that of $\kappa^R$ is positive. When $\rho_2$ is relatively high and $\rho_1$ is relatively low, both sensitivities are positive. Thus, the effect of the commission rate on delivery fees depends not only on who controls delivery but also on the relative effectiveness of restaurant quality and platform reputation efforts.

Under centralized decision-making, the platform also adopts blockchain endogenously. The optimal decisions are $q^C=8.7992$, $s^C=19.6880$, and $\kappa^C=1.1378$, and net total discounted profit is $10665.3090$, compared with $9480.5782$ in Mode P and $9493.6915$ in Mode R. Thus, $q^C>q^R>q^P$, $s^C>s^P>s^R$, and $\kappa^C<\kappa^R<\kappa^P$. Coordinating pricing and both effort choices raises total profit while lowering the delivery fee relative to either decentralized outcome.

\begin{figure}[!htbp]
\centering
\includegraphics[width=0.5\linewidth]{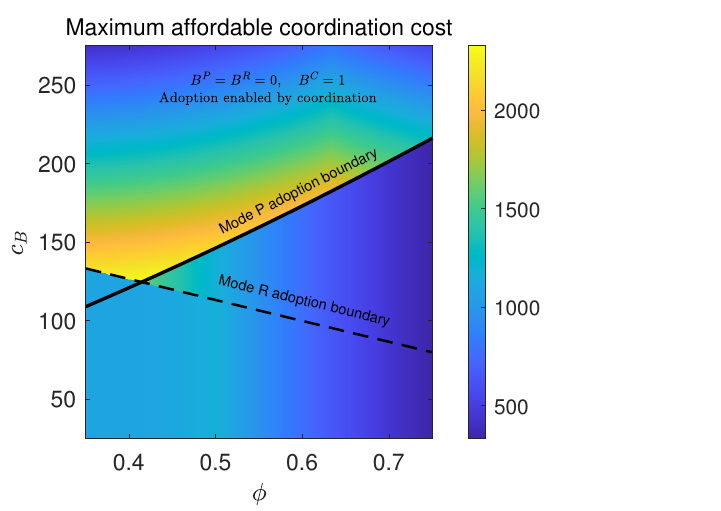}
\caption{Maximum affordable one-time coordination cost relative to the better decentralized delivery mode}
\label{fig:10-1}
\end{figure}

Within the parameter range displayed in Figure \ref{fig:10-1}, Mode C always adopts blockchain, consistent with the stronger adoption incentive created by coordination. By internalizing the restaurant's quality returns, the platform's reputation returns, and the savings from avoided packaging penalties, centralization increases the value generated by blockchain adoption. The figure reports the maximum one-time coordination cost that the centralized system can bear while still outperforming the better decentralized delivery mode. The two adoption boundaries divide the parameter space according to blockchain adoption under Modes P and R, and their upper envelope forms a V-shaped frontier. Immediately above this frontier, neither decentralized mode adopts blockchain, whereas coordination makes adoption worthwhile by pooling the restaurant's quality benefits with the platform's reputation and penalty-avoidance benefits. The coordination surplus is therefore largest near this frontier, where cooperation enables a technology investment that decentralized governance would forgo. Below the frontier, at least one decentralized mode already adopts blockchain; farther above the frontier, the higher blockchain operating cost absorbs more of the gains from coordinated adoption and reduces the affordable coordination cost.

\begingroup
\section{Summary}
\label{sec:Summary}

This paper develops a continuous-time Stackelberg differential game to examine delivery governance, dynamic effort, and blockchain adoption in a restaurant-platform supply chain. The central mechanism is sequential: delivery governance allocates residual claims on takeout demand; that allocation determines the parties' effort incentives and the accumulation of dish quality and delivery-service reputation; the resulting incentive structure determines how much operating value blockchain creates for the platform and whether the platform adopts it. Platform-provided delivery induces greater platform reputation effort but weaker restaurant quality effort, whereas restaurant-provided delivery produces the opposite ranking. Each decentralized mode consequently concentrates investment on the capability whose returns are most closely tied to its control over delivery. Delivery-fee comparisons depend jointly on commission allocation, environmental costs, and effort effectiveness. The numerical trajectories further show that Mode P trades lower initial platform profit for faster subsequent growth.

Blockchain adoption reduces the expected penalty for unrecovered meal boxes and slows delivery-service reputation decay. In Mode P, its operational effect is concentrated on the platform: reputation effort increases, while restaurant quality effort remains unchanged. In Mode R, stronger platform reputation is transmitted to the restaurant through delivery demand, increasing the delivery fee and both parties' efforts. The relative platform adoption value follows the same governance logic. When environmental penalty costs are low, Mode P is more valuable because the platform captures both commission and delivery-margin returns from reputation-supported demand. When penalty costs are high, Mode R can provide greater platform adoption value because the stronger restaurant quality effort expands the order base over which the platform saves on penalties for unrecovered meal boxes. In the intermediate region, a high commission favors Mode P, whereas a low commission favors Mode R by leaving more operating returns with the restaurant and strengthening quality-driven order expansion. Thus, delivery authority and commission allocation determine how the platform captures the gains from blockchain-induced operational improvements.

Centralized decision-making internalizes pricing and effort externalities, lowers the delivery fee, raises both efforts, and generates the highest total profit and blockchain operating-value gain. The greatest local scope for cooperation lies just above the decentralized adoption boundaries, where coordination enables blockchain adoption alongside operating improvements. Higher blockchain costs absorb more of this coordination surplus. The proposed two-way transfer-payment contract implements centralized decisions by sharing revenue, effort costs, blockchain operating costs, and environmental penalties. A feasible profit-sharing interval allows both parties to benefit from coordination.

Taken together, the results show why delivery governance is the organizing decision for green technology adoption in this supply chain. It determines who receives the returns from demand expansion, which party has the incentive to build quality or reputation, and how far blockchain's operating benefits can be transmitted beyond the adopting platform. Commission design, environmental penalties, and coordination contracts then determine whether those benefits remain privately appropriable or become shared improvements in pricing, quality, and reputation.

\subsection{Theoretical Implications}

This study reframes delivery governance as a dynamic allocation of residual claims rather than a logistical choice alone. Existing research primarily connects delivery arrangements with current commissions, prices, and fulfillment outcomes. Our analysis shows that the right to earn the delivery margin also determines who internalizes the future demand created by quality and reputation investment. This mechanism links delivery authority to the accumulation of operational capabilities and explains why reallocating the last mile can strengthen one investment while weakening the other through free riding and fragmented decision rights.

The analysis further shows that delivery governance defines the boundary of blockchain benefit spillovers and separates their operational reach from private adoption value. Restaurant-provided delivery transmits reputation improvements to restaurant quality effort, while the platform's private adoption value depends on its commission income and penalty savings. The distinction shifts attention from whether traceability creates value to whether the cost-bearing party can appropriate that value through commissions and delivery margins. By showing how centralization and transfer payments align private and system adoption incentives, the paper recasts green traceability as an organizational allocation problem involving decision rights, costs, and operating gains \citep{cole2019blockchain, behnke2020boundary}.

\subsection{Managerial Insights}

Table \ref{tab:5} translates the main results into decisions for the restaurant, platform, channel partners, and policymakers.
\endgroup

\begin{table}[!htbp]
\caption{Managerial implications by decision maker}\label{tab:5}
\centering
\setlength{\tabcolsep}{3pt}
\renewcommand{\arraystretch}{1.1}
\begin{tabular}{@{}>{\raggedright\arraybackslash}p{0.122\textwidth}>{\raggedright\arraybackslash}p{0.17\textwidth}>{\raggedright\arraybackslash}p{\dimexpr0.708\textwidth-4\tabcolsep\relax}@{}}
\toprule
\textbf{Decision maker} & \textbf{Decision} & \textbf{Managerial implication} \\
\midrule
Restaurant & Delivery governance and quality investment & Prefer restaurant-provided delivery when strengthening dish-quality investment is the priority. Under Mode R, the restaurant controls the delivery fee and captures the delivery margin, but should assess commission design because a higher commission can weaken its retained meal margin and quality incentive. \\
Platform & Delivery governance and reputation investment & Prefer platform-provided delivery when reputation building and delivery-price control are the priority. Under Mode P, the platform captures both commission and delivery-margin returns, but should evaluate the delivery fee and commission jointly because a higher commission may make a lower platform-set fee optimal. \\
 & Blockchain adoption & Compare blockchain operating and maintenance costs with the expected gains from avoiding penalties for unrecovered meal boxes and strengthening delivery-service reputation, accounting for the commission rate and delivery authority. Evaluate the platform's retained share of these gains alongside the operational improvements across the supply chain. \\
Restaurant \& platform & Whether to coordinate & Prioritize coordination just above decentralized blockchain adoption thresholds, where cooperation enables adoption and creates additional coordination surplus. Compare implementation costs with the resulting total-profit gain, accounting for the surplus absorbed by higher blockchain operating costs. \\
 & How to coordinate & Use two-way transfers that share quality and reputation effort costs, delivery revenue, blockchain operating costs, and avoided penalties. Agree on these transfers before operating decisions and select a sharing ratio within the feasible interval so that both parties benefit. \\
Policymaker & Recovery regulation and adoption support & Combine higher fines for unrecovered meal boxes with subsidies or tax credits for blockchain operation and maintenance. The former raises the cost of non-adoption, while the latter helps the platform cross the adoption threshold; higher fines alone can cause supply-chain activity to contract when blockchain is absent. \\
\bottomrule
\end{tabular}

\end{table}

Higher commissions favor Mode P's total profit without blockchain, while low technology costs extend this advantage to lower commissions through endogenous adoption. The parties' delivery preferences vary with blockchain adoption and its operating cost: Mode R adoption creates conflicting self-delivery preferences, whereas adoption only in Mode P initially aligns preferences toward platform delivery. Rising costs shift the platform toward restaurant delivery, while no adoption aligns both parties toward restaurant delivery. Dynamically, Mode P entails lower initial platform profit but faster growth, whereas Mode R offers stronger initial platform profitability and higher restaurant profit. Managers should assess margins, investment capacity, and planning horizon together.

Across these decisions, the overarching principle is to align control rights, residual returns, and cost responsibility. Delivery authority, commission design, green-technology cost sharing, and environmental regulation should therefore be designed jointly: the party expected to invest must retain a sufficient claim to the demand, delivery-margin, or penalty-avoidance gains created by that investment.

\FloatBarrier
\subsection{Limitations and Future Research}

The model's treatment of blockchain, consumer demand, and delivery operations suggests three directions for future research. First, blockchain affects reputation persistence and an exogenous packaging recovery rate. Endogenizing recovery decisions and incorporating implementation reliability and heterogeneous trust in digital verification would enrich the analysis of adoption incentives. Second, the restaurant-platform framework could be extended to include riders, heterogeneous consumers, deposit-return choices, and channel-specific quality differences. These extensions would connect delivery governance to social sustainability and gig-worker conditions \citep{lord2023sustainability}, closed-loop operations, and channel differentiation. Third, empirical validation using real-world platform data would complement the analytical findings. Combining empirical estimation with dynamic simulation would help examine broader parameter ranges, adjustment dynamics, and heterogeneous restaurant or platform types.

\section*{Statements and Declarations}

\subsection*{Funding}
This work was supported by the National Key R\&D Program of China (No. 2022YFA1003800), the Natural Science Foundation of Tianjin (No. 25JCJQJC00300), and the Tianjin Science and Technology Program (No. 25ZXZSSS00460) for R.G.; and the National Natural Science Foundation of China (No. 72301147) for S.M.

\subsection*{Competing interests}
The authors report no competing interests to declare.

\subsection*{Author contributions}
Enhui Ding: Methodology, Software, Formal analysis, Investigation, Writing -- original draft, Visualization.
Ran Gu: Conceptualization, Methodology, Writing -- original draft, Supervision, Validation, Funding acquisition.
Shigui Ma: Conceptualization, Writing -- review \& editing, Supervision, Project administration, Validation, Funding acquisition.

\subsection*{Data availability}
The analytical expressions and parameter values used in the numerical experiments are provided in the article and its supplementary information. No external datasets were used.

\subsection*{Use of generative AI}
The authors report generative AI was not used in their research or preparation of this manuscript.

\section*{Supplementary information}
Online Resource 1: Multi-platform competition extension, equilibrium solutions, comparative statics, and proofs of Propositions S1--S3.

\bibliography{restaurant-platform}

\appendix
\section{Proofs}
\label{app:proofs}
Throughout this appendix, let $\tau_B=c_0(1-\theta_B)$ denote the expected environmental penalty per takeout order.
For positive delivery fees and comparison across delivery modes, assume
\begin{compactmath}
\phi\tilde p>\tau_0, \qquad \psi\alpha-bp>\iota\kappa_0+\iota\max\{(1-\phi)\tilde p,\,\phi\tilde p-\tau_0\}.
\end{compactmath}
Economically, this requires that the takeout market is not overly small compared to delivery costs and the parties' per-order margins.

\noindent \textbf{Proof of Proposition 1}

Fix $B$ and the committed delivery fee $\kappa$. Since a constant term in the objective function does not affect effort or delivery-fee optimization for fixed $B$, we first omit $B c_B$. Let $V_R(Q,S)$ and $V_P(Q,S)$ denote the optimal present value functions for the restaurant and the platform, respectively. Here $V_P$ excludes blockchain operating costs; the full discounted platform profit is $V_P-Bc_B/r$, while the restaurant's value is unchanged. The Hamilton-Jacobi-Bellman equations for the restaurant and the platform are given by:
\begin{compactmath}
\begin{aligned}\textstyle
rV_R &\textstyle= \max_{q} \left\{\textstyle \tilde{p}[(1-\psi)\alpha - bp + kQ] + (1-\phi)\tilde{p}(\psi\alpha - bp - \iota\kappa + Q + S) \right.
\\ &\textstyle\qquad\left. {}- \frac{1}{2}q^2 + \frac{\partial V_R}{\partial Q}(\rho_1 q - \delta Q) + \frac{\partial V_R}{\partial S}(\rho_2 s - \sigma_B S) \right\},
\\\textstyle 
rV_P &\textstyle= \max_{s} \left\{\textstyle (\phi\tilde{p} + \kappa - \kappa_0 - \tau_B)(\psi\alpha - bp - \iota\kappa + Q + S) - \frac{1}{2}s^2 + \frac{\partial V_P}{\partial Q}(\rho_1 q - \delta Q) + \frac{\partial V_P}{\partial S}(\rho_2 s - \sigma_B S) \right\}.
\end{aligned}
\end{compactmath}

Taking the first-order partial derivatives of the right-hand sides of the HJB equations with respect to $q$ and $s$, and equating them to zero, we obtain the optimal dynamic effort strategies:
\begin{compactmath}
-q + \rho_1 \frac{\partial V_R}{\partial Q} = 0 \implies q = \rho_1 \frac{\partial V_R}{\partial Q},
\qquad
-s + \rho_2 \frac{\partial V_P}{\partial S} = 0 \implies s = \rho_2 \frac{\partial V_P}{\partial S}.
\end{compactmath}

The HJB equations now can be written in the following form:
\begin{compactmath}
\begin{aligned}\textstyle 
rV_R = &\textstyle\tilde{p}[(1-\psi)\alpha - bp + kQ] + (1-\phi)\tilde{p}(\psi\alpha - bp - \iota\kappa + Q + S)
\\ &\textstyle{}- \frac{1}{2}\left(\rho_1 \frac{\partial V_R}{\partial Q}\right)^2 + \frac{\partial V_R}{\partial Q}\left(\rho_1^2 \frac{\partial V_R}{\partial Q} - \delta Q\right) + \frac{\partial V_R}{\partial S}\left(\rho_2^2 \frac{\partial V_P}{\partial S} - \sigma_B S\right),
\\\textstyle 
rV_P = &\textstyle (\phi\tilde{p} + \kappa - \kappa_0 -\tau_B)(\psi\alpha - bp - \iota\kappa + Q + S)- \frac{1}{2}\left(\rho_2 \frac{\partial V_P}{\partial S}\right)^2 + \frac{\partial V_P}{\partial Q}\left(\rho_1^2 \frac{\partial V_R}{\partial Q} - \delta Q\right) + \frac{\partial V_P}{\partial S}\left(\rho_2^2 \frac{\partial V_P}{\partial S} - \sigma_B S\right).
\end{aligned}
\end{compactmath}

We conjecture that the optimal value functions are linear in the state variables $Q$ and $S$. Thus, we assume the following forms:
\begin{compactmath}
V_R(Q,S) = \alpha_1 Q + \alpha_2 S + \alpha_3,
\qquad
V_P(Q,S) = \beta_1 Q + \beta_2 S + \beta_3.
\end{compactmath}
where $\alpha_1, \alpha_2, \alpha_3, \beta_1, \beta_2, \beta_3$ are undetermined constant coefficients. Therefore, the optimal efforts can be rewritten as:
\begin{compactmath}
q = \rho_1 \alpha_1, \quad s = \rho_2 \beta_2.
\end{compactmath}

Substituting $V_R$ and $V_P$ back into the HJB equations, we have
\begin{compactmath}
\begin{aligned}\textstyle 
r(\alpha_1 Q + \alpha_2 S + \alpha_3) = &\textstyle \left[ (1+k-\phi)\tilde{p} - \delta \alpha_1 \right]Q + \left[ (1-\phi)\tilde{p} - \sigma_B \alpha_2 \right]S \\&\textstyle + \tilde{p}[(1-\psi)\alpha - bp] + (1-\phi)\tilde{p}(\psi\alpha - bp - \iota\kappa) + \frac{1}{2}\rho_1^2 \alpha_1^2 + \rho_2^2 \alpha_2 \beta_2,\\\textstyle 
r(\beta_1 Q + \beta_2 S + \beta_3) = &\textstyle \left( \phi\tilde{p} + \kappa - \kappa_0 - \tau_B - \delta \beta_1 \right)Q + \left( \phi\tilde{p} + \kappa - \kappa_0 - \tau_B - \sigma_B \beta_2 \right)S \\&\textstyle + (\phi\tilde{p} + \kappa - \kappa_0 - \tau_B)(\psi\alpha - bp - \iota\kappa) + \rho_1^2 \alpha_1 \beta_1 + \frac{1}{2}\rho_2^2 \beta_2^2.
\end{aligned}
\end{compactmath}

By comparing the coefficients, we can obtain the following system of equations:
\begin{compactmath}
\begin{aligned}\textstyle 
r\alpha_1 &\textstyle = (1+k-\phi)\tilde{p} - \delta \alpha_1, \\\textstyle 
r\alpha_2 &\textstyle = (1-\phi)\tilde{p} - \sigma_B\alpha_2, \\\textstyle 
r\alpha_3 &\textstyle = \tilde{p}[(1-\psi)\alpha - bp] + (1-\phi)\tilde{p}(\psi\alpha - bp - \iota\kappa) + \frac{1}{2}\rho_1^2 \alpha_1^2 + \rho_2^2 \alpha_2 \beta_2,\\\textstyle 
r\beta_1 &\textstyle = \phi\tilde{p} + \kappa - \kappa_0 - \tau_B - \delta \beta_1, \\\textstyle 
r\beta_2 &\textstyle = \phi\tilde{p} + \kappa - \kappa_0 - \tau_B - \sigma_B \beta_2, \\\textstyle 
r\beta_3 &\textstyle = (\phi\tilde{p} + \kappa - \kappa_0 - \tau_B)(\psi\alpha - bp - \iota\kappa) + \rho_1^2 \alpha_1 \beta_1 + \frac{1}{2}\rho_2^2 \beta_2^2.
\end{aligned}
\end{compactmath}

Solving the above six equations, we can obtain the undetermined coefficients:
\begin{compactmath}
\alpha_1 = \frac{(1+k-\phi)\tilde{p}}{r+\delta}, \quad \alpha_2 = \frac{(1-\phi)\tilde{p}}{r+\sigma_B}, \quad
\beta_1 = \frac{\phi\tilde{p}+\kappa-\kappa_0 - \tau_B}{r+\delta}, \quad \beta_2 = \frac{\phi\tilde{p}+\kappa-\kappa_0 - \tau_B}{r+\sigma_B},
\end{compactmath}
\begin{compactmath}
\alpha_3 =
\frac{\tilde{p}}{2r(r+\delta)^2(r+\sigma_B)^2}
\left\{
\begin{aligned}
&\textstyle
2\left[(1-\psi)\alpha-bp
+(1-\phi)(\psi\alpha-bp-\iota\kappa)\right]
(r+\delta)^2(r+\sigma_B)^2
\\
&\textstyle
+\rho_1^2(1+k-\phi)^2\tilde{p}(r+\sigma_B)^2
+2\rho_2^2(1-\phi)(\phi\tilde{p}+\kappa-\kappa_0-\tau_B)
(r+\delta)^2
\end{aligned}
\right\},
\end{compactmath}
\begin{compactmath}
\beta_3 = \frac{\phi\tilde{p}+\kappa-\kappa_0-\tau_B}{2r(r+\delta)^2(r+\sigma_B)^2}\{2(\psi\alpha-bp-\iota\kappa)(r+\delta)^2(r+\sigma_B)^2 + 2\rho_1^2(1+k-\phi)\tilde{p}(r+\sigma_B)^2 + \rho_2^2(\phi\tilde{p}+\kappa-\kappa_0-\tau_B)(r+\delta)^2\}.
\end{compactmath}

By backward induction, we now return to the initial delivery-fee decision and solve for the optimal constant strategy $\kappa$, anticipating the effort choices derived above. Since the initial states of dish quality and platform service reputation are both zero (i.e., $Q(0)=0$ and $S(0)=0$), the platform's value excluding blockchain operating costs evaluates to $V_P(0,0) = \beta_3$. The platform seeks to maximize $\beta_3$ by determining the optimal $\kappa$. To guarantee the existence of a mathematically meaningful and unique optimal solution, we assume that $2\iota (r + \sigma_B)^2 > \rho_2^2$. Under this assumption, we verify the second-order optimality condition of $\beta_3$ with respect to $\kappa$:
\begin{compactmath}
\frac{\partial^2 \beta_3}{\partial \kappa^2} = \frac{\rho_2^2-2\iota (r + \sigma_B)^2}{r (r + \sigma_B)^2} < 0.
\end{compactmath}
Since the second derivative is strictly negative, the objective function is strictly concave with respect to $\kappa$. By setting the first derivative to zero, i.e., $\frac{\partial \beta_3}{\partial \kappa} = 0$, we can solve for the optimal delivery fee:
\begin{compactmath}
\kappa = \frac{
\rho_1^2(1+k-\phi)\tilde p(r+\sigma_B)^2
+\rho_2^2(\phi\tilde p-\kappa_0-\tau_B)(r+\delta)^2+[\psi\alpha-bp-\iota(\phi\tilde p-\kappa_0-\tau_B)]
(r+\delta)^2(r+\sigma_B)^2}{(r+\delta)^2[2\iota(r+\sigma_B)^2-\rho_2^2]}.
\end{compactmath}

\noindent \textbf{Proof of Proposition 2}

Fix $B$ and the committed delivery fee $\kappa$. Since a constant term in the objective function does not affect effort or delivery-fee optimization for fixed $B$, we first omit $B c_B$. Let $V_R(Q,S)$ and $V_P(Q,S)$ denote the optimal present value functions for the restaurant and the platform, respectively. Here $V_P$ excludes blockchain operating costs; the full discounted platform profit is $V_P-Bc_B/r$, while the restaurant's value is unchanged. The Hamilton-Jacobi-Bellman equations for the restaurant and the platform are given by:
\begin{compactmath}
\begin{aligned}
\textstyle rV_R
&\textstyle = \max_q \left\{
\begin{aligned}
&\textstyle
\tilde{p}[(1-\psi)\alpha-bp+kQ]
+[(1-\phi)\tilde{p}+\kappa-\kappa_0]
(\psi\alpha-bp-\iota\kappa+Q+S)
\\
&\textstyle
-\frac{1}{2}q^2
+\frac{\partial V_R}{\partial Q}(\rho_1q-\delta Q)
+\frac{\partial V_R}{\partial S}(\rho_2s-\sigma_BS)
\end{aligned}
\right\},
\\
\textstyle rV_P
&\textstyle = \max_s \left\{
(\phi\tilde{p}-\tau_B)(\psi\alpha-bp-\iota\kappa+Q+S)
-\frac{1}{2}s^2
+\frac{\partial V_P}{\partial Q}(\rho_1q-\delta Q)
+\frac{\partial V_P}{\partial S}(\rho_2s-\sigma_BS)
\right\}.
\end{aligned}
\end{compactmath}

Taking the first-order partial derivatives of the right-hand sides of the HJB equations with respect to $q$ and $s$, and equating them to zero, we obtain the optimal dynamic effort strategies:
\begin{compactmath}
-q + \rho_1 \frac{\partial V_R}{\partial Q} = 0 \implies q = \rho_1 \frac{\partial V_R}{\partial Q},
\qquad
-s + \rho_2 \frac{\partial V_P}{\partial S} = 0 \implies s = \rho_2 \frac{\partial V_P}{\partial S}.
\end{compactmath}

The HJB equations now can be written in the following form:
\begin{compactmath}
\begin{aligned}\textstyle 
rV_R = &\textstyle \tilde{p}[(1-\psi)\alpha - bp + kQ] + [(1-\phi)\tilde{p} + \kappa - \kappa_0](\psi\alpha - bp - \iota\kappa + Q + S) \\&\textstyle- \frac{1}{2}\left(\rho_1 \frac{\partial V_R}{\partial Q}\right)^2 + \frac{\partial V_R}{\partial Q}\left(\rho_1^2 \frac{\partial V_R}{\partial Q} - \delta Q\right) + \frac{\partial V_R}{\partial S}\left(\rho_2^2 \frac{\partial V_P}{\partial S} - \sigma_B S\right),
\\\textstyle 
rV_P = &\textstyle  (\phi\tilde{p} - \tau_B)(\psi\alpha - bp - \iota\kappa + Q + S) - \frac{1}{2}\left(\rho_2 \frac{\partial V_P}{\partial S}\right)^2 + \frac{\partial V_P}{\partial Q}\left(\rho_1^2 \frac{\partial V_R}{\partial Q} - \delta Q\right) + \frac{\partial V_P}{\partial S}\left(\rho_2^2 \frac{\partial V_P}{\partial S} - \sigma_B S\right).
\end{aligned}
\end{compactmath}

We conjecture that the optimal value functions are linear in the state variables $Q$ and $S$. Thus, we assume the following forms:
\begin{compactmath}
V_R(Q,S) = \alpha_4 Q + \alpha_5 S + \alpha_6,
\qquad
V_P(Q,S) = \beta_4 Q + \beta_5 S + \beta_6.
\end{compactmath}
where $\alpha_4, \alpha_5, \alpha_6, \beta_4, \beta_5, \beta_6$ are undetermined constant coefficients. Therefore, the optimal efforts can be rewritten as:
\begin{compactmath}
q = \rho_1 \alpha_4, \quad s = \rho_2 \beta_5.
\end{compactmath}

Substituting $V_R$ and $V_P$ back into the HJB equations, we have
\begin{compactmath}
\begin{aligned}\textstyle 
r(\alpha_4 Q + \alpha_5 S + \alpha_6) ={}&\textstyle 
\left[(1+k-\phi)\tilde{p}+\kappa-\kappa_0-\delta\alpha_4\right]Q
+\left[(1-\phi)\tilde{p}+\kappa-\kappa_0-\sigma_B\alpha_5\right]S\\\textstyle 
&\textstyle +\tilde{p}[(1-\psi)\alpha-bp]
+[(1-\phi)\tilde{p}+\kappa-\kappa_0](\psi\alpha-bp-\iota\kappa)+\frac{1}{2}\rho_1^2\alpha_4^2+\rho_2^2\alpha_5\beta_5,\\\textstyle 
r(\beta_4 Q + \beta_5 S + \beta_6) ={}&\textstyle 
(\phi\tilde{p}-\tau_B-\delta\beta_4)Q
+(\phi\tilde{p}-\tau_B-\sigma_B\beta_5)S
\\ &\textstyle +(\phi\tilde{p}-\tau_B)(\psi\alpha-bp-\iota\kappa)
+\rho_1^2\alpha_4\beta_4+\frac{1}{2}\rho_2^2\beta_5^2.
\end{aligned}
\end{compactmath}

By comparing the coefficients, we can obtain the following system of equations:
\begin{compactmath}
\begin{aligned}\textstyle 
r\alpha_4 &\textstyle = (1+k-\phi)\tilde{p} + \kappa - \kappa_0 - \delta \alpha_4, \\\textstyle 
r\alpha_5 &\textstyle = (1-\phi)\tilde{p} + \kappa - \kappa_0 - \sigma_B\alpha_5, \\\textstyle 
r\alpha_6 &\textstyle = \tilde{p}[(1-\psi)\alpha - bp] + [(1-\phi)\tilde{p} + \kappa - \kappa_0](\psi\alpha - bp - \iota\kappa) + \frac{1}{2}\rho_1^2 \alpha_4^2 + \rho_2^2 \alpha_5 \beta_5,\\\textstyle 
r\beta_4 &\textstyle = \phi\tilde{p} - \tau_B - \delta\beta_4, \\\textstyle 
r\beta_5 &\textstyle = \phi\tilde{p} - \tau_B - \sigma_B\beta_5, \\\textstyle 
r\beta_6 &\textstyle = (\phi\tilde{p} - \tau_B)(\psi\alpha - bp - \iota\kappa) + \rho_1^2 \alpha_4 \beta_4 + \frac{1}{2}\rho_2^2 \beta_5^2.
\end{aligned}
\end{compactmath}

Solving the above six equations, we can obtain the undetermined coefficients:
\begin{compactmath}
\alpha_4 = \frac{(1+k-\phi)\tilde{p}+\kappa-\kappa_0}{r+\delta}, \quad \alpha_5 = \frac{(1-\phi)\tilde{p}+\kappa-\kappa_0}{r+\sigma_B}, \quad
\beta_4 = \frac{\phi\tilde{p} - \tau_B}{r+\delta}, \quad \beta_5 = \frac{\phi\tilde{p} - \tau_B}{r+\sigma_B},
\end{compactmath}
\begin{compactmath}
\alpha_6 =
\frac{1}{2r(r+\delta)^2(r+\sigma_B)^2}
\left\{
\begin{aligned}
&\textstyle
2\left\{[(1-\psi)\alpha-bp]\tilde{p}
+(\psi\alpha-bp-\iota\kappa)
[(1-\phi)\tilde{p}+\kappa-\kappa_0]\right\}
(r+\sigma_B)^2(r+\delta)^2
\\
&\textstyle
+\rho_1^2[(1+k-\phi)\tilde{p}+\kappa-\kappa_0]^2
(r+\sigma_B)^2
+2\rho_2^2(\phi\tilde{p}-\tau_B)
[(1-\phi)\tilde{p}+\kappa-\kappa_0](r+\delta)^2
\end{aligned}
\right\},
\end{compactmath}
\begin{compactmath}
\beta_6 = \frac{\phi\tilde{p}-\tau_B}{2r(r+\delta)^2(r+\sigma_B)^2}\{2(\psi\alpha-bp-\iota\kappa)(r+\delta)^2(r+\sigma_B)^2+2\rho_1^2[(1+k-\phi)\tilde{p}+\kappa-\kappa_0](r+\sigma_B)^2+\rho_2^2(\phi\tilde{p}-\tau_B)(r+\delta)^2\}.
\end{compactmath}

By backward induction, we now return to the initial delivery-fee decision and solve for the optimal constant strategy $\kappa$, anticipating the effort choices derived above. Since the initial states of dish quality and platform service reputation are both zero (i.e., $Q(0)=0$ and $S(0)=0$), the accumulated profit of the restaurant evaluates to $V_R(0,0) = \alpha_6$. The restaurant seeks to maximize $\alpha_6$ by determining the optimal $\kappa$. To guarantee the existence of a mathematically meaningful and unique optimal solution, we assume that $2\iota (r + \delta)^2 > \rho_1^2$. Under this assumption, we verify the second-order optimality condition of $\alpha_6$ with respect to $\kappa$:
\begin{compactmath}
\frac{\partial^2 \alpha_6}{\partial \kappa^2} = \frac{\rho_1^2-2\iota (r + \delta)^2}{r (r + \delta)^2} < 0.
\end{compactmath}
Since the second derivative is strictly negative, the objective function is strictly concave with respect to $\kappa$. By setting the first derivative to zero, i.e., $\frac{\partial \alpha_6}{\partial \kappa} = 0$, we can solve for the optimal delivery fee:
\begin{compactmath}
\kappa = \frac{\rho_1^2[(1+k-\phi)\tilde{p}-\kappa_0](r+\sigma_B)^2
+\rho_2^2(\phi\tilde{p}-\tau_B)(r+\delta)^2+\{\psi\alpha-bp-\iota[(1-\phi)\tilde{p}-\kappa_0]\}
(r+\delta)^2(r+\sigma_B)^2}{(r+\sigma_B)^2[2\iota(r+\delta)^2-\rho_1^2]}.
\end{compactmath}

\noindent \textbf{Proof of Proposition 3}

\begin{compactmath}
\kappa^P - \kappa^R = \frac{\iota (r+\delta)^2 [(1-2\phi)\tilde{p}+ \tau_0]}{2 \iota (r+\delta)^2 - \rho^2},
\end{compactmath}
\begin{compactmath}
\mbox{$\textstyle q^P-q^R = -\rho_1\frac{\rho_1^2(1+k-\phi)\tilde{p}+\rho_2^2(\phi\tilde{p}-\tau_0)+[\psi\alpha-bp-\iota((1-\phi)\tilde{p}+\kappa_0)](r+\delta)^2}{(r+\delta)[2\iota(r+\delta)^2-\rho_1^2]} <-\rho_1\frac{\rho_1^2(1+k-\phi)\tilde{p}+\rho_2^2(\phi\tilde{p}-\tau_0)}{(r+\delta)[2\iota(r+\delta)^2-\rho_1^2]}<0,$}
\end{compactmath}
\begin{compactmath}
\mbox{$\textstyle s^P-s^R = \rho_2\frac{\rho_1^2(1+k-\phi)\tilde{p}+\rho_2^2(\phi\tilde{p}-\tau_0)+[\psi\alpha-bp-\iota(\phi\tilde{p}+\kappa_0-\tau_0)](r+\sigma_0)^2}{(r+\sigma_0)[2\iota(r+\sigma_0)^2-\rho_2^2]} >\rho_2\frac{\rho_1^2(1+k-\phi)\tilde{p}+\rho_2^2(\phi\tilde{p}-\tau_0)}{(r+\sigma_0)[2\iota(r+\sigma_0)^2-\rho_2^2]}>0.$}
\end{compactmath}

\noindent \textbf{Proof of Proposition 4}

For $\rho_1$,
\begin{compactmath}
\frac{\partial\kappa^P}{\partial\rho_1}
=\frac{2\rho_1(1+k-\phi)\tilde{p}(r+\sigma_0)^2}
{(r+\delta)^2[2\iota(r+\sigma_0)^2-\rho_2^2]}>0,\,
\frac{\partial q^P}{\partial\rho_1}
=\frac{(1+k-\phi)\tilde{p}}{r+\delta}>0,\,
\frac{\partial s^P}{\partial\rho_1}
=\frac{2\rho_1\rho_2(1+k-\phi)\tilde{p}(r+\sigma_0)}
{(r+\delta)^2[2\iota(r+\sigma_0)^2-\rho_2^2]}>0.
\end{compactmath}
\begin{compactmath}
\frac{\partial\kappa^R}{\partial\rho_1}
=\frac{2\rho_1[(1+k-\phi)\tilde{p}+\kappa^R-\kappa_0]}
{2\iota(r+\delta)^2-\rho_1^2}>0,\,
\frac{\partial q^R}{\partial\rho_1}
=\frac{[(1+k-\phi)\tilde{p}+\kappa^R-\kappa_0]
[2\iota(r+\delta)^2+\rho_1^2]}
{(r+\delta)[2\iota(r+\delta)^2-\rho_1^2]}>0,\,
\frac{\partial s^R}{\partial\rho_1}=0.
\end{compactmath}

For $\rho_2$,
\begin{compactmath}
\frac{\partial\kappa^P}{\partial\rho_2}
=\frac{2\rho_2[\phi\tilde{p}+\kappa^P-\kappa_0-\tau_0]}
{2\iota(r+\sigma_0)^2-\rho_2^2}>0,\,
\frac{\partial q^P}{\partial\rho_2}=0,\,
\frac{\partial s^P}{\partial\rho_2}
=\frac{[\phi\tilde{p}+\kappa^P-\kappa_0-\tau_0]
[2\iota(r+\sigma_0)^2+\rho_2^2]}
{(r+\sigma_0)[2\iota(r+\sigma_0)^2-\rho_2^2]}>0.
\end{compactmath}
\begin{compactmath}
\frac{\partial\kappa^R}{\partial\rho_2}
=\frac{2\rho_2(\phi\tilde{p}-\tau_0)(r+\delta)^2}
{(r+\sigma_0)^2[2\iota(r+\delta)^2-\rho_1^2]}>0,\,
\frac{\partial q^R}{\partial\rho_2}
=\frac{2\rho_1\rho_2(\phi\tilde{p}-\tau_0)(r+\delta)}
{(r+\sigma_0)^2[2\iota(r+\delta)^2-\rho_1^2]}>0,\,
\frac{\partial s^R}{\partial\rho_2}
=\frac{\phi\tilde{p}-\tau_0}{r+\sigma_0}>0.
\end{compactmath}

For $\phi$,
\begin{compactmath}
\frac{\partial\kappa^P}{\partial\phi}
=\frac{\tilde{p}(-\lambda+\mu-1)}{2-\mu},\, 
\frac{\partial q^P}{\partial\phi}
=-\frac{\rho_1\tilde{p}}{r+\delta}<0,\,
\frac{\partial s^P}{\partial\phi}
=\frac{\rho_2\tilde{p}(1-\lambda)}{(r+\sigma_0)(2-\mu)}.
\end{compactmath}
\begin{compactmath}
\frac{\partial\kappa^R}{\partial\phi}
=\frac{\tilde{p}(1-\lambda+\mu)}{2-\lambda},\,
\frac{\partial q^R}{\partial\phi}
=\frac{\rho_1\tilde{p}(\mu-1)}{(r+\delta)(2-\lambda)},\,
\frac{\partial s^R}{\partial\phi}
=\frac{\rho_2\tilde{p}}{r+\sigma_0}>0.
\end{compactmath}

For $\tau_0$,
\begin{compactmath}
\frac{\partial\kappa^P}{\partial\tau_0}
=\frac{(1-\mu)}{2-\mu},\,
\frac{\partial q^P}{\partial\tau_0}
=0,\,
\frac{\partial s^P}{\partial\tau_0}
=-\frac{\rho_2\iota(r+\sigma_0)}
{2\iota(r+\sigma_0)^2-\rho_2^2}<0.
\end{compactmath}
\begin{compactmath}
\frac{\partial\kappa^R}{\partial\tau_0}
=-\frac{\rho_2^2(r+\delta)^2}
{(r+\sigma_0)^2[2\iota(r+\delta)^2-\rho_1^2]}<0,\,
\frac{\partial q^R}{\partial\tau_0}
=-\frac{\rho_1\rho_2^2(r+\delta)}
{(r+\sigma_0)^2[2\iota(r+\delta)^2-\rho_1^2]}<0,\,
\frac{\partial s^R}{\partial\tau_0}
=-\frac{\rho_2}{r+\sigma_0}<0.
\end{compactmath}
Since $\partial\tau_0/\partial c_0=1-\theta_0>0$ and $\partial\tau_0/\partial\theta_0=-c_0<0$, the sensitivities to $c_0$ have the same signs as those to $\tau_0$, while the sensitivities to $\theta_0$ have the opposite signs.

\noindent \textbf{Proof of Proposition 5}

For Mode P, direct differentiation of \(s^P\), after substituting
\(\kappa^P\), gives
\begin{compactmath}
\frac{\partial s^P}{\partial\sigma_B}
=
-\frac{\rho_2[2\iota(r+\sigma_B)^2+\rho_2^2]}
{[2\iota(r+\sigma_B)^2-\rho_2^2]^2}
\left[
\frac{\rho_1^2(1+k-\phi)\tilde p}{(r+\delta)^2}
+\psi\alpha-bp+\iota(\phi\tilde p-\kappa_0-\tau_B)
\right]<0,\,
\frac{\partial s^P}{\partial\tau_B}
=-\frac{\rho_2\iota(r+\sigma_B)}
{2\iota(r+\sigma_B)^2-\rho_2^2}<0.
\end{compactmath}
Blockchain adoption reduces both components from $(\sigma_0,\tau_0)$ to $(\sigma_1,\tau_1)$. Hence
\(s^P|_{B=1}>s^P|_{B=0}\).
Since 
$
q^P=\rho_1\frac{(1+k-\phi)\tilde p}{r+\delta}
$ 
contains neither \(\sigma_B\) nor \(\tau_B\),
\(q^P|_{B=1}=q^P|_{B=0}\).

Direct subtraction gives
\begin{compactmath}
\kappa^P|_{B=1}-\kappa^P|_{B=0}=\frac{(A_P-\iota\tau_0)\mu\nu(2+\nu)}{\iota(2-\mu)[2-\mu(1+\nu)^2]}-\frac{[1-\mu(1+\nu)^2](\tau_0-\tau_1)}{2-\mu(1+\nu)^2}.
\end{compactmath}
The first term is positive. If $\mu(1+\nu)^2\geq 1$, the second term is nonnegative. If $\mu(1+\nu)^2<1$, direct rearrangement gives
\begin{compactmath}
\kappa^P|_{B=1}>\kappa^P|_{B=0}\quad\Longleftrightarrow\quad c_0<\tilde c_0,\qquad \tilde c_0=\frac{A_P\mu\nu(2+\nu)}{\iota\{(1-\theta_0)\mu\nu(2+\nu)+(2-\mu)[1-\mu(1+\nu)^2](\theta_1-\theta_0)\}}.
\end{compactmath}

For Mode R,
\begin{compactmath}
\frac{\partial\kappa^R}{\partial\sigma_B}
=-\frac{2\rho_2^2(\phi\tilde p-\tau_B)(r+\delta)^2}
{(r+\sigma_B)^3[2\iota(r+\delta)^2-\rho_1^2]}<0,
\qquad
\frac{\partial\kappa^R}{\partial\tau_B}
=-\frac{\rho_2^2(r+\delta)^2}
{(r+\sigma_B)^2[2\iota(r+\delta)^2-\rho_1^2]}<0.
\end{compactmath}
Moreover,
\begin{compactmath}
\frac{\partial q^R}{\partial \sigma_B}
=\frac{\rho_1}{r+\delta}\frac{\partial\kappa^R}{\partial \sigma_B}<0,
\qquad
\frac{\partial q^R}{\partial \tau_B}
=\frac{\rho_1}{r+\delta}\frac{\partial\kappa^R}{\partial \tau_B}<0,
\qquad
\frac{\partial s^R}{\partial\sigma_B}
=-\rho_2\frac{\phi\tilde p-\tau_B}{(r+\sigma_B)^2}<0,
\qquad
\frac{\partial s^R}{\partial\tau_B}
=-\frac{\rho_2}{r+\sigma_B}<0.
\end{compactmath}
Therefore, the blockchain-induced reductions in \(\sigma_B\) and
\(\tau_B\) increase \(\kappa^R\), \(q^R\), and \(s^R\).

\noindent \textbf{Derivation of $\Delta V_P$ and $\Delta V_R$}

\begin{compactmath}
V_P(B):=\left.\beta_3\right|_{\kappa=\kappa^P},
\qquad
V_R(B):=\left.\beta_6\right|_{\kappa=\kappa^R}.
\end{compactmath}
Write 
$
A_P=\psi\alpha-bp
+\iota\lambda(1+k-\phi)\tilde p
+\iota(\phi\tilde p-\kappa_0)$, 
$A_R=\psi\alpha-bp
+\iota\left[(1-\phi)\tilde p-\kappa_0\right]
+\iota\lambda k\tilde p,
$
substitution and simplification give
\begin{compactmath}
\Delta V_P = V_P(1)-V_P(0)
=\frac{1}{2r\iota}
\left\{
\frac{\left[A_P-\iota \tau_1\right]^2}
{\textstyle 2-\mu(1+\nu)^2}
-\frac{\left[A_P-\iota\tau_0\right]^2}{2-\mu}
\right\},
\end{compactmath}
\begin{compactmath}
\Delta V_R = V_R(1)-V_R(0)
=\frac{1}{2r(2-\lambda)}
\left\{
2(\tau_0-\tau_1) A_R
+\iota\lambda\mu
\left[
(1+\nu)^2\left[\phi\tilde p-\tau_1\right]^2
-\left[\phi\tilde p-\tau_0\right]^2
\right]
\right\}.
\end{compactmath}
The constant blockchain operating cost is excluded from both value
differences. Its discounted value is 
$
\int_0^\infty e^{-rt}c_B\,\mathrm{d}t=c_B/r
$.

Therefore, in Mode \(M\in\{P,R\}\), the platform adopts blockchain if and
only if 
$
\Delta V_M-c_B/r>0,
$ 
or, equivalently, \(c_B<r\Delta V_M\). Mode P has a stronger adoption
incentive than Mode R if and only if \(\Delta V_P>\Delta V_R\).

\noindent \textbf{Proof of Proposition 6}

As \(\rho_1\to0\), equivalently \(\lambda\to0\), write 
$A_P^0:=\psi\alpha-bp+\iota(\phi\tilde p-\kappa_0)$, 
$A_R^0:=\psi\alpha-bp+\iota\left[(1-\phi)\tilde p-\kappa_0\right]$.

For part (1), at \(c_0=0\),
\begin{compactmath}
\left.(\Delta V_P-\Delta V_R)\right|_{\,c_0=0}
=\frac{(A_P^0)^2}{2r\iota}
\left[
\frac{1}
{\textstyle 2-\mu(1+\nu)^2}
-\frac{1}{2-\mu}
\right]>0,\qquad
\frac{\partial^2(\Delta V_P-\Delta V_R)}{\partial c_0^2}
=\frac{\iota}{r}\left[\frac{(1-\theta_1)^2}{2-\mu(1+\nu)^2}-\frac{(1-\theta_0)^2}{2-\mu}\right]<0.
\end{compactmath}
The strict inequality follows from $1-\theta_1\leq(1-\theta_0)[2-\mu(1+\nu)^2]/(2-\mu)$ and $0<2-\mu(1+\nu)^2<2-\mu$. Hence the difference is a downward-opening quadratic in \(c_0\). Therefore,
there exists a unique positive threshold \(c_0^*\) such that
\(\Delta V_P>\Delta V_R\) when \(c_0<c_0^*\), whereas
\(\Delta V_P<\Delta V_R\) when \(c_0>c_0^*\). The threshold \(c_0^*\) is
the unique positive solution of
\begin{compactmath}
\frac{1}{\iota}
\left\{
\frac{(A_P^0-\iota\tau_1)^2}{2-\mu(1+\nu)^2}
-\frac{(A_P^0-\iota\tau_0)^2}{2-\mu}
\right\}
-(\tau_0-\tau_1)A_R^0=0.
\end{compactmath}

For part (2), let $M:=\psi\alpha-bp-\iota\kappa_0$.
At \(\phi=0\), direct simplification gives $\left.(\Delta V_P-\Delta V_R)\right|_{\phi=0}<0$ if and only if
\begin{compactmath}
\begin{aligned}
&\iota^2\left[(1-\theta_0)^2-\frac{(2-\mu)(1-\theta_1)^2}{2-\mu(1+\nu)^2}\right]c_0^2\\
&+\iota\left\{(2-\mu)(\theta_1-\theta_0)(M+\iota\tilde p)-2M\left[(1-\theta_0)-\frac{(2-\mu)(1-\theta_1)}{2-\mu(1+\nu)^2}\right]\right\}c_0\\
&>\frac{\mu\nu(2+\nu)M^2}{2-\mu(1+\nu)^2}.
\end{aligned}
\end{compactmath}
Similarly, at \(\rho_1=0\) and \(\phi=1\), $\left.(\Delta V_P-\Delta V_R)\right|_{\phi=1}>0$ if and only if
\begin{compactmath}
\begin{aligned}
&\iota^2\left[(1-\theta_0)^2-\frac{(2-\mu)(1-\theta_1)^2}{2-\mu(1+\nu)^2}\right]c_0^2\\
&+\iota\left\{(2-\mu)(\theta_1-\theta_0)M-2(M+\iota\tilde p)\left[(1-\theta_0)-\frac{(2-\mu)(1-\theta_1)}{2-\mu(1+\nu)^2}\right]\right\}c_0\\
&<\frac{\mu\nu(2+\nu)(M+\iota\tilde p)^2}{2-\mu(1+\nu)^2}.
\end{aligned}
\end{compactmath}

Let \(\underline c_0\) be the unique positive root obtained by replacing
the first inequality with equality, and let \(\overline c_0\) be the unique
positive root obtained from the second inequality. The two endpoint
assumptions are therefore equivalent to $\underline c_0<c_0<\overline c_0$.

When \(\rho_1=0\), differentiating
\(\Delta V_P-\Delta V_R\) with respect to \(\phi\) gives
\begin{compactmath}
\frac{\partial(\Delta V_P-\Delta V_R)}{\partial\phi}
=\frac{\tilde p}{2r}
\left\{
2A_P^0
\left[
\frac{1}{\textstyle 2-\mu(1+\nu)^2}
-\frac{1}{2-\mu}
\right]+2\iota c_0\left[\frac{1-\theta_0}{2-\mu}-\frac{1-\theta_1}{2-\mu(1+\nu)^2}\right]
+\iota(\theta_1-\theta_0)c_0
\right\}>0.
\end{compactmath}
Here the first term is positive since $M>0$, the second is nonnegative by the recovery-rate condition, and the third is nonnegative. Thus \(\Delta V_P-\Delta V_R\) is strictly increasing in \(\phi\). The two
endpoint inequalities imply, by continuity, that there exists a unique
positive threshold \(\phi^*\in(0,1)\) such that
\(\Delta V_P<\Delta V_R\) when \(\phi<\phi^*\), whereas
\(\Delta V_P>\Delta V_R\) when \(\phi>\phi^*\).

The interval is nonempty. When \(c_0=\underline c_0\),
\(\Delta V_P-\Delta V_R\) equals zero at \(\phi=0\). Since this difference
is strictly increasing in \(\phi\), it is strictly positive at \(\phi=1\).
By part (1), when \(\phi=1\), \(\overline c_0\) is precisely the unique
positive threshold \(c_0^*\). Hence \(\underline c_0<\overline c_0\), and
the interval \((\underline c_0,\overline c_0)\) is nonempty.

\noindent \textbf{Proof of Proposition 7}

Fix $B$ and the committed delivery fee $\kappa$. Since a constant term in the objective function does not affect effort or delivery-fee optimization for fixed $B$, we first omit $B c_B$. Let $V_C(Q,S)$ denote the optimal present value function for the centralized system. Here $V_C$ excludes blockchain operating costs; the full discounted system profit is $V_C-Bc_B/r$. The Hamilton-Jacobi-Bellman equation for the centralized system is given by:
\begin{compactmath}
\begin{aligned}\textstyle 
rV_C = \max_{q, s} \left\{\begin{aligned}&\textstyle \tilde{p}[(1-\psi)\alpha - bp + kQ] + (\tilde{p} + \kappa - \kappa_0 - \tau_B)(\psi\alpha - bp - \iota\kappa + Q + S)
\\ &\textstyle - \frac{1}{2}q^2 - \frac{1}{2}s^2 + \frac{\partial V_C}{\partial Q}(\rho_1 q - \delta Q) + \frac{\partial V_C}{\partial S}(\rho_2 s - \sigma_B S) \end{aligned}\right\}.
\end{aligned}
\end{compactmath}

Taking the first-order partial derivatives of the right-hand side of the HJB equation with respect to $q$ and $s$, and equating them to zero, we obtain the optimal dynamic effort strategies:
\begin{compactmath}
-q + \rho_1 \frac{\partial V_C}{\partial Q} = 0 \implies q = \rho_1 \frac{\partial V_C}{\partial Q},\qquad
-s + \rho_2 \frac{\partial V_C}{\partial S} = 0 \implies s = \rho_2 \frac{\partial V_C}{\partial S}.
\end{compactmath}

The HJB equation now can be written in the following form:
\begin{compactmath}
\begin{aligned}\textstyle 
rV_C &\textstyle = \tilde{p}[(1-\psi)\alpha - bp + kQ] + (\tilde{p} + \kappa - \kappa_0 - \tau_B)(\psi\alpha - bp - \iota\kappa + Q + S)
\\ &\textstyle - \frac{1}{2}\left(\rho_1 \frac{\partial V_C}{\partial Q}\right)^2 - \frac{1}{2}\left(\rho_2 \frac{\partial V_C}{\partial S}\right)^2 + \frac{\partial V_C}{\partial Q}\left(\rho_1^2 \frac{\partial V_C}{\partial Q} - \delta Q\right) + \frac{\partial V_C}{\partial S}\left(\rho_2^2 \frac{\partial V_C}{\partial S} - \sigma_B S\right).
\end{aligned}
\end{compactmath}

We conjecture that the optimal value function is linear in the state variables $Q$ and $S$. Thus, we assume the following form:
\begin{compactmath}
V_C(Q,S) = \gamma_1 Q + \gamma_2 S + \gamma_3,
\end{compactmath}
where $\gamma_1, \gamma_2, \gamma_3$ are undetermined constant coefficients. Therefore, the optimal efforts can be rewritten as:
\begin{compactmath}
q = \rho_1 \gamma_1, \quad s = \rho_2 \gamma_2.
\end{compactmath}

Substituting $V_C$ back into the HJB equation, we have
\begin{compactmath}
\begin{aligned}\textstyle 
r(\gamma_1 Q + \gamma_2 S + \gamma_3) = &\textstyle \left[ (1+k)\tilde{p} + \kappa - \kappa_0 - \tau_B - \delta \gamma_1 \right]Q + \left[ \tilde{p} + \kappa - \kappa_0 - \tau_B - \sigma_B \gamma_2 \right]S \\\textstyle 
&\textstyle + \tilde{p}[(1-\psi)\alpha - bp] + (\tilde{p} + \kappa - \kappa_0 - \tau_B)(\psi\alpha - bp - \iota\kappa) + \frac{1}{2}\rho_1^2 \gamma_1^2 + \frac{1}{2}\rho_2^2 \gamma_2^2.
\end{aligned}
\end{compactmath}

By comparing the coefficients, we can obtain the following system of equations:
\begin{compactmath}
\begin{aligned}\textstyle 
r\gamma_1 &\textstyle = (1+k)\tilde{p} + \kappa - \kappa_0 - \tau_B - \delta \gamma_1, \\\textstyle 
r\gamma_2 &\textstyle = \tilde{p} + \kappa - \kappa_0 - \tau_B - \sigma_B \gamma_2, \\\textstyle 
r\gamma_3 &\textstyle = \tilde{p}[(1-\psi)\alpha - bp] + (\tilde{p} + \kappa - \kappa_0 - \tau_B)(\psi\alpha - bp - \iota\kappa) + \frac{1}{2}\rho_1^2 \gamma_1^2 + \frac{1}{2}\rho_2^2 \gamma_2^2.
\end{aligned}
\end{compactmath}

Solving the above three equations, we can obtain the undetermined coefficients:
\begin{compactmath}
\gamma_1 = \frac{(1+k)\tilde{p} + \kappa - \kappa_0 - \tau_B}{r+\delta}, \quad \gamma_2 = \frac{\tilde{p} + \kappa - \kappa_0 - \tau_B}{r+\sigma_B},
\end{compactmath}
\begin{compactmath}
\gamma_3=\frac{2\{(\psi\alpha-bp-\iota\kappa)(\tilde{p}+\kappa-\kappa_0-\tau_B)+[(1-\psi)\alpha-bp]\tilde{p}\}(r+\delta)^2(r+\sigma_B)^2+\rho_1^2[(1+k)\tilde{p}+\kappa-\kappa_0-\tau_B]^2(r+\sigma_B)^2+\rho_2^2(\tilde{p}+\kappa-\kappa_0-\tau_B)^2(r+\delta)^2}{2r(r+\delta)^2(r+\sigma_B)^2}.
\end{compactmath}

By backward induction, we now return to the initial delivery-fee decision and solve for the optimal constant strategy $\kappa$, anticipating the effort choices derived above. Since the initial states of dish quality and platform service reputation are both zero (i.e., $Q(0)=0$ and $S(0)=0$), the system's value excluding blockchain operating costs evaluates to $V_C(0,0) = \gamma_3$. The centralized system seeks to maximize $\gamma_3$ by determining the optimal $\kappa$. To guarantee the existence of a mathematically meaningful and unique optimal solution, we assume that $2\iota(r + \delta)^2(r + \sigma_B)^2 > \rho_1^2(r + \sigma_B)^2 + \rho_2^2(r + \delta)^2$. Under this assumption, we verify the second-order optimality condition of $\gamma_3$ with respect to $\kappa$:
\begin{compactmath}
\frac{\partial^2 \gamma_3}{\partial \kappa^2} = \frac{\rho_1^2 (r + \sigma_B)^2 + \rho_2^2 (r + \delta)^2-2\iota (r + \delta)^2 (r + \sigma_B)^2}{r (r + \delta)^2 (r + \sigma_B)^2} < 0.
\end{compactmath}
Since the second derivative is strictly negative, the objective function is strictly concave with respect to $\kappa$. By setting the first derivative to zero, i.e., $\frac{\partial \gamma_3}{\partial \kappa} = 0$, we can solve for the optimal delivery fee:
\begin{compactmath}
\kappa=\frac{
\rho_1^2[(1+k)\tilde{p}-\kappa_0-\tau_B](r+\sigma_B)^2
+\rho_2^2(\tilde{p}-\kappa_0-\tau_B)(r+\delta)^2+[\psi\alpha-bp-\iota(\tilde p-\kappa_0-\tau_B)]
(r+\delta)^2(r+\sigma_B)^2}
{2\iota(r+\delta)^2(r+\sigma_B)^2
-\rho_1^2(r+\sigma_B)^2-\rho_2^2(r+\delta)^2}.
\end{compactmath}

\noindent \textbf{Proof of Proposition 8}

\begin{compactmath}
\begin{aligned}\textstyle 
\kappa^P - \kappa^C &\textstyle = \frac{2 \iota^2 (r+\delta)^4 \tilde{p}(1-\phi) - \rho^2 (r+\delta)^2 [\psi\alpha-bp + \iota \tilde{p}(3-2\phi) - \iota(\tau_B+\kappa_0)] - k \tilde{p} \rho^4}{2 [2 \iota (r+\delta)^2 - \rho^2][\iota (r+\delta)^2 - \rho^2]}\\\textstyle 
&\textstyle > \frac{2 \iota^2 (r+\delta)^4 \tilde{p}(1-\phi) - \rho^2 (r+\delta)^2 [\psi\alpha-bp + \iota \tilde{p}(3+k-2\phi) -\iota(\tau_B+\kappa_0)]}{2 [2 \iota (r+\delta)^2 - \rho^2][\iota (r+\delta)^2 - \rho^2]} \geq 0
\end{aligned}
\end{compactmath}
when $
\rho \leq \sqrt{\frac{2 \tilde{p} \iota^2 (r+\delta)^2 (1 - \phi)}{\psi\alpha-bp + (3+k-2\phi)\iota \tilde{p}-\iota(\tau_B+\kappa_0)}}$.
\begin{compactmath}
\begin{aligned}\textstyle 
\kappa^R - \kappa^C &\textstyle = \frac{2 \iota^2 (r+\delta)^4 (\phi \tilde{p} - \tau_B) - \rho^2 (r+\delta)^2 [\psi\alpha-bp + \iota \tilde{p}(1+2\phi) - \iota(3\tau_B+\kappa_0)] - k \tilde{p} \rho^4}{2 [2 \iota (r+\delta)^2 - \rho^2][\iota (r+\delta)^2 - \rho^2]}\\\textstyle 
&\textstyle > \frac{2 \iota^2 (r+\delta)^4 (\phi \tilde{p} - \tau_B) - \rho^2 (r+\delta)^2 [\psi\alpha-bp + \iota \tilde{p}(1+k+2\phi) - \iota(3\tau_B+\kappa_0)]}{2 [2 \iota (r+\delta)^2 - \rho^2][\iota (r+\delta)^2 - \rho^2]} \geq 0
\end{aligned}
\end{compactmath}
when $
\rho \leq \sqrt{\frac{2 \iota^2 (r+\delta)^2 (\phi \tilde{p} - \tau_B)}{\psi\alpha-bp + (1+k+2\phi)\iota \tilde{p} - \iota(3\tau_B+\kappa_0)}}$.
\begin{compactmath}
\begin{aligned}\textstyle 
q^C - q^R &\textstyle = \frac{\rho\left\{
2 \iota^2 (r+\delta)^4 (\phi \tilde{p} - \tau_B)+ \rho^2 (r+\delta)^2 [\psi\alpha-bp-\iota (4\phi-1)\tilde{p}- \iota(\kappa_0-3\tau_B)]+ (k \tilde{p} + 2 \tilde{p} \phi - 2 \tau_B) \rho^4
\right\}}{2(r+\delta) [2 \iota (r+\delta)^2 - \rho^2][\iota (r+\delta)^2 - \rho^2]}\\\textstyle 
&\textstyle \geq \frac{\rho\{2\iota^2(r+\delta)^4(\phi\tilde p-\tau_B)+(k\tilde p+2\phi\tilde p-2\tau_B)\rho^4\}}{2(r+\delta)[2\iota(r+\delta)^2-\rho^2][\iota(r+\delta)^2-\rho^2]}>0.
\end{aligned}
\end{compactmath}
when $
\psi\alpha-bp \geq \iota [(4\phi-1)\tilde{p}+ \kappa_0-3\tau_B]^+$.
\begin{compactmath}
\begin{aligned}\textstyle 
s^C - s^P &\textstyle = \frac{\rho\left\{
2 \iota^2 (r+\delta)^4 \tilde{p}(1-\phi)+ \rho^2 (r+\delta)^2 [\psi\alpha-bp - \iota(3-4\phi)\tilde{p} - \iota(\tau_B+\kappa_0)]+ (2+k - 2\phi)\tilde{p} \rho^4
\right\}}{2(r+\delta) [2 \iota (r+\delta)^2 - \rho^2][\iota (r+\delta)^2 - \rho^2]}\\\textstyle 
&\textstyle \geq \frac{\rho\{2\iota^2(r+\delta)^4\tilde p(1-\phi)+(2+k-2\phi)\tilde p\rho^4\}}{2(r+\delta)[2\iota(r+\delta)^2-\rho^2][\iota(r+\delta)^2-\rho^2]}>0.
\end{aligned}
\end{compactmath}
when $
\psi\alpha-bp \geq \iota [(3-4\phi)\tilde{p} + \tau_B + \kappa_0]^+$. Since Proposition 3 gives $q^R>q^P$ and $s^P>s^R$, the proof is complete. 

\noindent \textbf{Derivation of $\Delta V_C$}

\begin{compactmath}
V_C(B):=\left.\gamma_3\right|_{\kappa=\kappa^C}.
\end{compactmath}
Write $
A_C=\psi\alpha-bp
+\iota(\tilde p-\kappa_0)
+\iota\lambda k\tilde p$, 
substitution and simplification give
\begin{compactmath}
\Delta V_C=V_C(1)-V_C(0)
=\frac{1}{2r\iota}
\left\{
\frac{\left[A_C-\iota \tau_1\right]^2}
{\textstyle 2-\lambda
-\mu(1+\nu)^2}
-\frac{\left[A_C-\iota\tau_0\right]^2}
{2-\lambda-\mu}
\right\}.
\end{compactmath}
The constant blockchain operating cost is excluded from this value
difference. Its discounted value is $
\int_0^\infty e^{-rt}c_B\,\mathrm{d}t=c_B/r$. 

Therefore, the centralized system adopts blockchain if and only if
\(c_B<r\Delta V_C\).

\noindent \textbf{Proof of Proposition 9}

Interior feasibility and Mode C's strict concavity condition give $\tau_1<\tau_0<\phi\tilde p$, $\mu<\mu(1+\nu)^2<2-\lambda$. The market assumption implies $A_R>\iota(1-\phi)\tilde p$.
For the comparison with Mode P, define
\begin{compactmath}
F(v,z):=\frac{(A_R+\iota v)^2}{2r\iota(2-\lambda-z)}
-\frac{[A_R+\iota v+\iota(\lambda-1)(1-\phi)\tilde p]^2}{2r\iota(2-z)}.
\end{compactmath}
Since $A_C=A_R+\iota\phi\tilde p$ and $A_P=A_C+\iota(\lambda-1)(1-\phi)\tilde p$, direct simplification gives
\begin{compactmath}
\Delta V_C-\Delta V_P
=F\left(\phi\tilde p-\tau_1,\mu(1+\nu)^2\right)
-F\left(\phi\tilde p-\tau_0,\mu\right).
\end{compactmath}
For $v\in[\phi\tilde p-\tau_0,\phi\tilde p-\tau_1]$ and $z\in[\mu,\mu(1+\nu)^2]$, the market assumption and interior feasibility give $A_R>\iota(1-\phi)\tilde p$ and $v>0$, while Mode C's concavity condition gives $0<z<2-\lambda$. Holding $A_R$ and $\lambda$ fixed,
\begin{compactmath}
\frac{\partial F}{\partial v}
=\frac{\lambda(A_R+\iota v)-\iota(\lambda-1)(1-\phi)\tilde p(2-\lambda-z)}
{r(2-\lambda-z)(2-z)}>0.
\end{compactmath}
The numerator is positive for $0<\lambda\leq1$. For $1<\lambda<2$,
\begin{compactmath}
\lambda(A_R+\iota v)-\iota(\lambda-1)(1-\phi)\tilde p(2-\lambda-z)
>\iota(1-\phi)\tilde p[1+(\lambda-1)^2+(\lambda-1)z]>0.
\end{compactmath}
Furthermore, $\partial F/\partial v>0$ implies the first inequality below, since the difference between the two fractions equals $r\,\partial F/\partial v$. The second inequality follows from $A_R+\iota v+\iota(\lambda-1)(1-\phi)\tilde p=[A_R-\iota(1-\phi)\tilde p]+\iota v+\iota\lambda(1-\phi)\tilde p>0$:
\begin{compactmath}
\frac{A_R+\iota v}{2-\lambda-z}>
\frac{A_R+\iota v+\iota(\lambda-1)(1-\phi)\tilde p}{2-z}>0,
\end{compactmath}
and hence
\begin{compactmath}
\frac{\partial F}{\partial z}
=\frac{1}{2r\iota}\left\{
\frac{(A_R+\iota v)^2}{(2-\lambda-z)^2}
-\frac{[A_R+\iota v+\iota(\lambda-1)(1-\phi)\tilde p]^2}{(2-z)^2}
\right\}>0.
\end{compactmath}
Therefore, $F\left(\phi\tilde p-\tau_1,\mu(1+\nu)^2\right)>F\left(\phi\tilde p-\tau_0,\mu\right)$, and hence $\Delta V_C>\Delta V_P$.

For the comparison with Mode R, define
\begin{compactmath}
G(v,z):=\frac{(A_R+\iota v)^2}{2r\iota(2-\lambda-z)}
-\frac{A_Rv}{r(2-\lambda)}
-\frac{\iota\lambda zv^2}{2r(2-\lambda)}.
\end{compactmath}
Since $A_C=A_R+\iota\phi\tilde p$, direct simplification gives
\begin{compactmath}
\Delta V_C-\Delta V_R
=G\left(\phi\tilde p-\tau_1,\mu(1+\nu)^2\right)
-G\left(\phi\tilde p-\tau_0,\mu\right).
\end{compactmath}
For $v\in[\phi\tilde p-\tau_0,\phi\tilde p-\tau_1]$ and $z\in[\mu,\mu(1+\nu)^2]$, the market assumption and interior feasibility give $A_R>0$ and $v>0$, while Mode C's concavity condition gives $0<z<2-\lambda$. Holding $A_R$ and $\lambda$ fixed,
\begin{compactmath}
\frac{\partial G}{\partial v}
=\frac{A_Rz}{r(2-\lambda)(2-\lambda-z)}
+\frac{\iota v}{r}\left[\frac{1}{2-\lambda-z}-\frac{\lambda z}{2-\lambda}\right]>0,
\end{compactmath}
where
\begin{compactmath}
\frac{1}{2-\lambda-z}>\frac{1}{2-\lambda}\geq\lambda>\frac{\lambda z}{2-\lambda},
\qquad 1-\lambda(2-\lambda)=(1-\lambda)^2\geq0.
\end{compactmath}
The weak inequalities become equalities only at $\lambda=1$; the other inequalities are strict because $0<z<2-\lambda$.
Furthermore,
\begin{compactmath}
\frac{\partial G}{\partial z}
=\frac{(A_R+\iota v)^2}{2r\iota(2-\lambda-z)^2}
-\frac{\iota\lambda v^2}{2r(2-\lambda)}
>\frac{\iota v^2}{2r}\left[\frac{1}{(2-\lambda-z)^2}-\frac{\lambda}{2-\lambda}\right]
>\frac{\iota v^2(1-\lambda)^2}{2r(2-\lambda)^2}\geq0.
\end{compactmath}
The first inequality is strict since $A_R,v>0$, and the second since $z>0$. The final equality holds only at $\lambda=1$, where $\partial G/\partial z$ remains strictly positive.
Therefore, $G\left(\phi\tilde p-\tau_1,\mu(1+\nu)^2\right)>G\left(\phi\tilde p-\tau_0,\mu\right)$, and hence $\Delta V_C>\Delta V_R$.

\noindent \textbf{Proof of Proposition 10}

Let the superscript $T$ denote profits and values after the transfers. Using $\tilde c=c_0(1-\theta_B)$ and combining the regular transfers with the additional payment $(1-\phi)Bc_B$, direct substitution gives, for $M\in\{P,R\}$, $\pi_R^{T,M}=(1-\phi)\pi_C$, $\pi_P^{T,M}=\phi\pi_C$.
Including blockchain operating costs in all value functions, $V_R^{T,M}=(1-\phi)V_C$ and $V_P^{T,M}=\phi V_C$. Since $0<\phi<1$, these positive multipliers leave the value-function FOCs for $q$, $s$, and $\kappa$ unchanged. Moreover, $V_P^{T,M}(B=1)-V_P^{T,M}(B=0)
=\phi[V_C(B=1)-V_C(B=0)]$, 
so the platform's blockchain decision also coincides with the centralized decision. Thus the contract implements $(q^C,s^C,\kappa^C,B^C)$ and allocates system profit in the ratio $(1-\phi):\phi$. 

\noindent \textbf{Proof of Remark 1}

Fix any \(\phi\in(0,1)\) and either decentralized outside option
\(M\in\{P,R\}\). The centralized value \(V_C\) is independent of \(\phi\),
whereas the decentralized values depend on \(\phi\). The strict coordination
surplus satisfies $V_C>V_R^M(\phi)+V_P^M(\phi)$.
For any given \(\phi\), define $\underline\phi=V_P^M(\phi)/V_C$, $\overline\phi=1-V_R^M(\phi)/V_C$.
The strict surplus inequality implies
$0<\underline\phi<\overline\phi<1$. For any
$\phi^*\in(\underline\phi,\overline\phi)$, $\phi^*V_C>V_P^M(\phi)$, $(1-\phi^*)V_C>V_R^M(\phi)$. 
Thus both parties strictly prefer the coordinating contract to the decentralized case.

\end{document}


\begin{center}
{\Large\bfseries Online Resource 1 for\\[4pt]
\textit{Who Should Deliver? Delivery Governance and Blockchain Adoption in a Restaurant-Platform Supply Chain}}
\end{center}

\section{Extension: Multi-Platform Competition}
\label{sec:Extension: Multi-Platform Competition}

This section extends the baseline setting to a market with one restaurant and $N\geq2$ identical online food delivery platforms, indexed by $i,j\in\{1,2,\dots,N\}$ with $i\neq j$. The extension preserves the original continuous-time structure while introducing horizontal rivalry among platforms. This is a natural extension for managerial analysis because restaurants often list simultaneously on several platforms, while platform competition can reshape restaurant visibility, pricing, and order allocation, inducing platforms to compete for consumers through fees, visibility, and reputation \citep{ji2024balance, li2025regulating}.

Two additional parameters capture platform competition. For the symmetric solutions below, all platforms use the same blockchain status, $B_i=B$, so that $\sigma_{B_i}=\sigma_B$ and $\tilde c_{B_i}=\tilde c=c_0(1-\theta_B)$. The parameter $\xi>0$ measures the negative effect of rival platforms' reputation-building efforts on platform $i$'s service reputation, as competing efforts can dilute consumer attention and weaken the relative value of platform $i$'s own reputation-building activity. The parameter $\eta>0$ measures the substitution effect of rival platforms' accumulated reputations on platform $i$'s demand, whereby stronger reputational capital among competitors diverts some orders away from platform $i$.

The state equations become
\begin{equation*}
\begin{aligned}
Q'(t) &= \rho_1 q(t)-\delta Q(t), \qquad Q(0)=0, \\
S_i'(t) &= \rho_2 s_i(t)-\xi\sum_{j\neq i}s_j(t)-\sigma_{B_i}S_i(t), \qquad S_i(0)=0,
\end{aligned}
\end{equation*}
and the sales volumes are
\begin{equation*}
D_{Pi}(t)=a_1-bp-\iota\kappa_i+Q(t)+S_i(t)-\eta\sum_{j\neq i}S_j(t),
\end{equation*}
\begin{equation*}
D_R(t)=a_2-bp+kQ(t).
\end{equation*}

The restaurant's state equation remains unchanged because dish quality is still determined by the restaurant's own investment process. By contrast, each platform's reputation stock is now affected by both its own service effort and competitors' interference. Likewise, takeout demand on platform $i$ retains the same basic structure as in the baseline model but now includes a term capturing the negative effect of rival platforms' accumulated reputations. The dine-in channel remains unaffected by platform rivalry.

To ensure that each platform's own service effort dominates aggregate rival interference in reputation accumulation and that its own reputation has a larger effect on demand than the combined reputation of its rivals, assume $\xi<\frac{\rho_2}{N-1}$ and $\eta<\frac{1}{N-1}$.

\subsubsection*{Mode NP: Platform-Provided Delivery with $N$ Platforms}

In Mode NP, the restaurant chooses $q(t)$, whereas each platform $i$ independently chooses $\kappa_i$ and $s_i(t)$. The profit functions are
\begin{equation*}
\pi_R(t)=(p-p_0)D_R(t)+(1-\phi)(p-p_0)\sum_{i=1}^N D_{Pi}(t)-\frac{1}{2}q(t)^2,
\end{equation*}
\begin{equation*}
\pi_{Pi}(t)=\big[\phi(p-p_0)+\kappa_i-\kappa_0-\tilde c_{B_i}\big]D_{Pi}(t)-\frac{1}{2}s_i(t)^2-B_ic_B,
\end{equation*}
\begin{equation*}
V_R=\max_{q(t)}\int_0^\infty e^{-rt}\pi_R(t)\,\mathrm{d}t,
\qquad
V_{Pi}=\max_{s_i(t),\kappa_i}\int_0^\infty e^{-rt}\pi_{Pi}(t)\,\mathrm{d}t.
\end{equation*}

\subsubsection*{Mode NR: Restaurant-Provided Delivery with $N$ Platforms}

In Mode NR, the restaurant chooses $q(t)$ and $\kappa_i$ for each platform, whereas each platform $i$ independently chooses $s_i(t)$. The profit functions are
\begin{equation*}
\pi_R(t)=(p-p_0)D_R(t)+\sum_{i=1}^N\big[(1-\phi)(p-p_0)+\kappa_i-\kappa_0\big]D_{Pi}(t)-\frac{1}{2}q(t)^2,
\end{equation*}
\begin{equation*}
\pi_{Pi}(t)=\big[\phi(p-p_0)-\tilde c_{B_i}\big]D_{Pi}(t)-\frac{1}{2}s_i(t)^2-B_ic_B,
\end{equation*}
\begin{equation*}
V_R=\max_{q(t),\kappa_i}\int_0^\infty e^{-rt}\pi_R(t)\,\mathrm{d}t,
\qquad
V_{Pi}=\max_{s_i(t)}\int_0^\infty e^{-rt}\pi_{Pi}(t)\,\mathrm{d}t.
\end{equation*}

Let $\chi=\rho_2+\xi\eta(N-1)$ and $\Lambda=\chi[1-\eta(N-1)][\rho_2-\xi(N-1)]$.

\begin{proposition}[Solution to Mode NP with $N$ platforms]
Assume that $
2\iota(r+\sigma_B)^2>
[\rho_2+\xi\eta(N-1)]^2$. 
Under platform-provided delivery with $N$ platforms, the equilibrium decisions are
\begin{equation*}
q^{NP}=\rho_1\frac{[k+N(1-\phi)]\tilde{p}}{r+\delta}, \qquad
s^{NP}=\frac{\chi(\phi\tilde{p}+\kappa_i^{NP}-\kappa_0-\tilde c)}{r+\sigma_B},
\end{equation*}
\begin{equation*}
\kappa_i^{NP}=
\frac{
\big[a_1-bp-\iota(\phi\tilde{p}-\tilde c-\kappa_0)\big](r+\delta)^2(r+\sigma_B)^2 +\rho_1^2\tilde{p}[k+N(1-\phi)](r+\sigma_B)^2 +\Lambda(\phi\tilde{p}-\tilde c-\kappa_0)(r+\delta)^2
}{
(r+\delta)^2\big[2\iota(r+\sigma_B)^2-\Lambda\big]
}.
\end{equation*}
\end{proposition}

\begin{proposition}[Solution to Mode NR with $N$ platforms]
Assume that $2\iota(r+\delta)^2>N\rho_1^2$. Under restaurant-provided delivery with $N$ platforms, the equilibrium decisions are
\begin{equation*}
q^{NR}=\rho_1\frac{\tilde{p}k+N[(1-\phi)\tilde{p}+\kappa_i^{NR}-\kappa_0]}{r+\delta}, \qquad
s^{NR}=\frac{\chi(\phi\tilde{p}-\tilde c)}{r+\sigma_B},
\end{equation*}
\begin{equation*}
\kappa_i^{NR}=
\frac{
\big[a_1-bp-\iota((1-\phi)\tilde{p}-\kappa_0)\big](r+\delta)^2(r+\sigma_B)^2 +\rho_1^2\big[k\tilde{p}+N((1-\phi)\tilde{p}-\kappa_0)\big](r+\sigma_B)^2 +\Lambda(\phi\tilde{p}-\tilde c)(r+\delta)^2
}{
(r+\sigma_B)^2\big[2\iota(r+\delta)^2-N\rho_1^2\big]
}.
\end{equation*}
\end{proposition}

We next examine how the number of platforms and the intensity of platform rivalry affect the equilibrium decisions.

\begin{proposition}[Sensitivity to platform competition]
Assume that $\eta$ and $\xi$ are sufficiently large. The sensitivity signs are reported in Table \ref{tab:4}.
\end{proposition}

\begin{table}[!htbp]
\centering
\setlength{\tabcolsep}{3pt}
\begin{tabular}{ccccccc}
\toprule
 & \multicolumn{3}{c}{Mode NP} & \multicolumn{3}{c}{Mode NR} \\
 & $\kappa_i^{NP}$ & $q^{NP}$ & $s^{NP}$ & $\kappa_i^{NR}$ & $q^{NR}$ & $s^{NR}$ \\
\midrule
$N$ & $-^{\dagger}$ & $+$ & $+$ & $-^{\dagger}$ & $+$ & $+$ \\
$\eta$ & $-$ & $0$ & $+$ & $-$ & $-$ & $+$ \\
$\xi$ & $-$ & $0$ & $+$ & $-$ & $-$ & $+$ \\
\bottomrule
\end{tabular}
\vspace{2pt}

\begin{minipage}{0.96\columnwidth}
\centering
$^{\dagger}$ Holds for $\rho_1\to0$ and, by continuity, for sufficiently small positive $\rho_1$.
\end{minipage}
\caption{Sensitivity analysis results under multi-platform competition.}
\label{tab:4}
\end{table}

In Mode NP, horizontal rivalry is absorbed primarily within the platform layer. A higher $\eta$ intensifies demand substitution, whereas a higher $\xi$ increases the adverse effect of rival efforts on reputation accumulation. Each platform responds by lowering $\kappa_i^{NP}$ to protect order volume and raising $s^{NP}$ to offset the stronger competitive pressure, combining defensive pricing with greater reputation investment. Because neither rivalry parameter directly enters the restaurant's marginal return to quality, $q^{NP}$ remains unchanged, indicating that the restaurant's quality decision is insulated from changes in competitive intensity. An increase in $N$, by contrast, expands the channels over which the restaurant's common quality stock generates returns and therefore raises $q^{NP}$; it also raises $s^{NP}$ as each platform faces more rivals. When the restaurant's quality-building effectiveness is limited, the additional demand support from quality is insufficient to offset the stronger pricing pressure, and $\kappa_i^{NP}$ decreases as $N$ increases.

Mode NR transmits platform rivalry more directly to the restaurant. More platforms expand the restaurant's market reach and raise $q^{NR}$, while the resulting increase in aggregate rivalry induces platforms to raise $s^{NR}$. When the restaurant's quality-building effectiveness is limited, however, the quality-supported demand expansion cannot fully offset the pricing pressure created by additional platforms, leading the restaurant to lower the per-platform delivery fee $\kappa_i^{NR}$. Higher $\eta$ or $\xi$ produces a different response: platforms raise $s^{NR}$ to defend their market positions, but stronger substitution and reputation interference weaken the effective demand contribution of the platform network. The restaurant consequently lowers $\kappa_i^{NR}$ to support demand, which reduces its delivery margin and weakens the incentive to invest in quality, causing $q^{NR}$ to decline.

The results therefore distinguish channel expansion from greater competitive intensity. Increasing $N$ broadens market access and can strengthen the restaurant's quality incentive despite downward pressure on the per-platform delivery fee, whereas increases in $\eta$ and $\xi$ intensify rivalry without adding distribution channels. Platform-provided delivery contains most of these competitive effects within platform pricing and reputation investment, while restaurant-provided delivery transmits them to the restaurant's delivery fee and quality effort. Retaining delivery control thus allows the restaurant to benefit more directly from channel expansion but also exposes it more strongly to the competitive pressure created by platform competition.

\clearpage
\appendix
\section*{Proofs for the Multi-Platform Competition Extension}

\section*{Proof of Proposition S1}
Fix platform $i$, and let $\kappa_{-i}$ and $s_{-i}$ denote the common strategies of the other platforms. Assume $B_i=B$ and omit the constant term $Bc_B$. The HJB equations are
\begin{align*}
rV_R = \max_{q} \bigg\{ &\tilde{p}[(1-\psi)\alpha - bp + kQ] + (1-\phi)\tilde{p} \sum_{m=1}^N \bigg(\psi\alpha - bp - \iota\kappa_m + Q + S_m - \eta \sum_{l \neq m} S_l\bigg) \\
&- \frac{1}{2}q^2 + \frac{\partial V_R}{\partial Q}(\rho_1 q - \delta Q) + \sum_{m=1}^N \frac{\partial V_R}{\partial S_m}\bigg(\rho_2 s_m - \xi \sum_{l \neq m} s_l - \sigma_B S_m\bigg) \bigg\},
\\
rV_{Pi} = \max_{s_i} \bigg\{ &(\phi\tilde{p} + \kappa_i - \kappa_0 - \tau_B)\bigg(\psi\alpha - bp - \iota\kappa_i + Q + S_i - \eta \sum_{j \neq i} S_j\bigg) - \frac{1}{2}s_i^2 + \frac{\partial V_{Pi}}{\partial Q}(\rho_1 q - \delta Q) \\
&+ \frac{\partial V_{Pi}}{\partial S_i}\bigg(\rho_2 s_i - \xi \sum_{j \neq i} s_j - \sigma_B S_i\bigg) + \sum_{j \neq i} \frac{\partial V_{Pi}}{\partial S_j}\bigg(\rho_2 s_j - \xi s_i - \xi \sum_{k \neq i, j} s_k - \sigma_B S_j\bigg) \bigg\}.
\end{align*}

The effort FOCs are
\[
-q + \rho_1 \frac{\partial V_R}{\partial Q} = 0 \implies q = \rho_1 \frac{\partial V_R}{\partial Q},
\qquad 
-s_i + \rho_2 \frac{\partial V_{Pi}}{\partial S_i} - \xi \sum_{j \neq i} \frac{\partial V_{Pi}}{\partial S_j} = 0 \implies s_i = \rho_2 \frac{\partial V_{Pi}}{\partial S_i} - \xi \sum_{j \neq i} \frac{\partial V_{Pi}}{\partial S_j}.
\]

Let the value functions be
\[
V_R(Q, S_1, \dots, S_N) = \alpha_7 Q + \alpha_8 \sum_{m=1}^N S_m + \alpha_9,
\qquad 
V_{Pi}(Q, S_1, \dots, S_N) = \beta_7 Q + \beta_8 S_i + \beta_9 \sum_{j \neq i} S_j + \beta_{10}(\kappa_i;\kappa_{-i}),
\]
then
\[
q = \rho_1 \alpha_7, \quad s_i = \rho_2 \beta_8 - \xi(N-1)\beta_9.
\]

Coefficient matching gives
\[
\alpha_7 = \frac{[k+N(1-\phi)]\tilde{p}}{r+\delta}, \qquad
\alpha_8 = \frac{(1-\phi)\tilde{p}[1-\eta(N-1)]}{r+\sigma_B}, \qquad
\beta_7 = \frac{m(\kappa_i)}{r+\delta}, \qquad
\beta_8 = \frac{m(\kappa_i)}{r+\sigma_B}, \qquad
\beta_9 = -\frac{\eta m(\kappa_i)}{r+\sigma_B},
\]
\[
\alpha_9=\frac{1}{r}\left\{\tilde{p}[(1-\psi)\alpha-bp]+N(1-\phi)\tilde{p}(\psi\alpha-bp-\iota\kappa)+\frac{\rho_1^2\tilde{p}^2[k+N(1-\phi)]^2}{2(r+\delta)^2}+\frac{N(1-\phi)\tilde{p}\Lambda m(\kappa)}{(r+\sigma_B)^2}\right\},
\]
\[
\beta_{10}(\kappa_i;\kappa_{-i})=\frac{1}{r}\left\{m(\kappa_i)(\psi\alpha-bp-\iota\kappa_i)+\frac{\rho_1^2\tilde{p}[k+N(1-\phi)]m(\kappa_i)}{(r+\delta)^2}+\frac{\chi^2m(\kappa_i)^2}{2(r+\sigma_B)^2}+\frac{(\Lambda-\chi^2)m(\kappa_i)m(\kappa_{-i})}{(r+\sigma_B)^2}\right\}.
\]
where $m(x)=\phi\tilde{p}+x-\kappa_0-\tau_B$, $\chi=\rho_2+\xi\eta(N-1)$.
Hence
\[
q^{NP}=\rho_1\alpha_7, \qquad
s_i=\frac{\chi m(\kappa_i)}{r+\sigma_B}, \qquad
s_{-i}=\frac{\chi m(\kappa_{-i})}{r+\sigma_B}.
\]

The delivery fee FOC for platform $i$ is
\[
\frac{\partial\beta_{10}}{\partial\kappa_i}
=\frac{1}{r}\left\{\psi\alpha-bp-\iota(2\kappa_i+\phi\tilde{p}-\kappa_0-\tau_B)
+\frac{\rho_1^2\tilde{p}[k+N(1-\phi)]}{(r+\delta)^2}+\frac{\chi^2m(\kappa_i)+(\Lambda-\chi^2)m(\kappa_{-i})}{(r+\sigma_B)^2}
\right\}=0,
\]
where $
\Lambda=\chi[1-\eta(N-1)][\rho_2-\xi(N-1)]$.
Assume $2\iota(r+\sigma_B)^2>\chi^2$,
then
\[
\frac{\partial^2\beta_{10}}{\partial\kappa_i^2}
=\frac{\chi^2-2\iota(r+\sigma_B)^2}{r(r+\sigma_B)^2}<0.
\]
Setting $\kappa_i=\kappa_{-i}=\kappa^{NP}$ gives
\[
\kappa^{NP}=
\frac{\rho_1^2[k+N(1-\phi)]\tilde{p}(r+\sigma_B)^2
+\Lambda(\phi\tilde{p}-\kappa_0-\tau_B)(r+\delta)^2
+[\psi\alpha-bp-\iota(\phi\tilde{p}-\kappa_0-\tau_B)](r+\delta)^2(r+\sigma_B)^2
}{(r+\delta)^2[2\iota(r+\sigma_B)^2-\Lambda]}.
\]
\hfill $\square$
\section*{Proof of Proposition S2}
Fix platform $i$, let $\boldsymbol{\kappa}=(\kappa_1,\dots,\kappa_N)$, and let $\kappa_{-i}$ and $s_{-i}$ denote the common strategies of the other platforms. Assume $B_i=B$ and omit the constant term $Bc_B$. The HJB equations are
\begin{align*}
rV_R = \max_{q} \bigg\{ &\tilde{p}[(1-\psi)\alpha - bp + kQ] + \sum_{m=1}^N [(1-\phi)\tilde{p} + \kappa_m - \kappa_0]\bigg(\psi\alpha - bp - \iota\kappa_m + Q + S_m - \eta \sum_{l \neq m} S_l\bigg) \\
&- \frac{1}{2}q^2 + \frac{\partial V_R}{\partial Q}(\rho_1 q - \delta Q) + \sum_{m=1}^N \frac{\partial V_R}{\partial S_m}\bigg(\rho_2 s_m - \xi \sum_{l \neq m} s_l - \sigma_B S_m\bigg) \bigg\},
\\
rV_{Pi} = \max_{s_i} \bigg\{ &(\phi\tilde{p} - \tau_B)\bigg(\psi\alpha - bp - \iota\kappa_i + Q + S_i - \eta \sum_{j \neq i} S_j\bigg) - \frac{1}{2}s_i^2 + \frac{\partial V_{Pi}}{\partial Q}(\rho_1 q - \delta Q) \\
&+ \frac{\partial V_{Pi}}{\partial S_i}\bigg(\rho_2 s_i - \xi \sum_{j \neq i} s_j - \sigma_B S_i\bigg) + \sum_{j \neq i} \frac{\partial V_{Pi}}{\partial S_j}\bigg(\rho_2 s_j - \xi s_i - \xi \sum_{m \neq i, j} s_m - \sigma_B S_j\bigg) \bigg\}.
\end{align*}

The effort FOCs are
\[
-q + \rho_1 \frac{\partial V_R}{\partial Q} = 0 \implies q = \rho_1 \frac{\partial V_R}{\partial Q},
\qquad
-s_i + \rho_2 \frac{\partial V_{Pi}}{\partial S_i} - \xi \sum_{j \neq i} \frac{\partial V_{Pi}}{\partial S_j} = 0 \implies s_i = \rho_2 \frac{\partial V_{Pi}}{\partial S_i} - \xi \sum_{j \neq i} \frac{\partial V_{Pi}}{\partial S_j}.
\]

Let the value functions be
\[
V_R(Q,S_1,\dots,S_N)=\alpha_{10}Q+\sum_{m=1}^N\alpha_{11,m}S_m+\alpha_{12}(\boldsymbol{\kappa}),
\qquad
V_{Pi}(Q,S_1,\dots,S_N)=\beta_{11}Q+\beta_{12}S_i+\beta_{13}\sum_{j\neq i}S_j+\beta_{14}(\boldsymbol{\kappa}),
\]
then
\[
q=\rho_1\alpha_{10}, \quad s_i=\rho_2\beta_{12}-\xi(N-1)\beta_{13}.
\]

Coefficient matching gives
\[
\alpha_{10}=\frac{\tilde{p}k+\sum_{j=1}^Nw_j}{r+\delta}, \qquad
\alpha_{11,i}=\frac{w_i-\eta\sum_{j\neq i}w_j}{r+\sigma_B}, \qquad
\beta_{11}=\frac{\phi\tilde{p}-\tau_B}{r+\delta}, \qquad
\beta_{12}=\frac{\phi\tilde{p}-\tau_B}{r+\sigma_B}, \qquad
\beta_{13}=-\frac{\eta(\phi\tilde{p}-\tau_B)}{r+\sigma_B},
\]
\[
\alpha_{12}(\boldsymbol{\kappa})=\frac{1}{r}\left\{\begin{aligned}&\tilde{p}[(1-\psi)\alpha-bp]+\sum_{i=1}^N[(1-\phi)\tilde{p}+\kappa_i-\kappa_0](\psi\alpha-bp-\iota\kappa_i)\\ &{}+\frac{\rho_1^2\left\{\tilde{p}k+\sum_{i=1}^N[(1-\phi)\tilde{p}+\kappa_i-\kappa_0]\right\}^2}{2(r+\delta)^2}+\frac{\Lambda(\phi\tilde{p}-\tau_B)\sum_{i=1}^N[(1-\phi)\tilde{p}+\kappa_i-\kappa_0]}{(r+\sigma_B)^2}\end{aligned}\right\},
\]
\[
\beta_{14}(\boldsymbol{\kappa})=\frac{1}{r}\left\{(\phi\tilde{p}-\tau_B)(\psi\alpha-bp-\iota\kappa_i)+\frac{\rho_1^2(\phi\tilde{p}-\tau_B)\left\{\tilde{p}k+\sum_{j=1}^N[(1-\phi)\tilde{p}+\kappa_j-\kappa_0]\right\}}{(r+\delta)^2}+\frac{(\Lambda-\chi^2/2)(\phi\tilde{p}-\tau_B)^2}{(r+\sigma_B)^2}\right\},
\]
where $w_i=(1-\phi)\tilde{p}+\kappa_i-\kappa_0$, $\chi=\rho_2+\xi\eta(N-1)$.

Hence
\[
q^{NR}=\rho_1\frac{\tilde{p}k+\sum_{j=1}^Nw_j}{r+\delta}, \qquad
s_i=s_{-i}=\frac{\chi(\phi\tilde{p}-\tau_B)}{r+\sigma_B}.
\]
The delivery fee FOC for $\kappa_i$ is
\[
\frac{\partial\alpha_{12}}{\partial\kappa_i}
=\frac{1}{r}\left\{
\psi\alpha-bp-\iota(\kappa_i+w_i)
+\frac{\rho_1^2\left[\tilde{p}k+\sum_{j=1}^Nw_j\right]}{(r+\delta)^2}
+\frac{\Lambda(\phi\tilde{p}-\tau_B)}{(r+\sigma_B)^2}
\right\}=0,
\]
where $\Lambda=\chi[1-\eta(N-1)][\rho_2-\xi(N-1)]$.
The Hessian is
\[
\nabla_{\boldsymbol{\kappa}}^2\alpha_{12}
=\frac{1}{r}\left[
-2\iota I_N+\frac{\rho_1^2}{(r+\delta)^2}\boldsymbol{1}\boldsymbol{1}^{\mathsf T}
\right].
\]
Assume $2\iota(r+\delta)^2>N\rho_1^2$,
then the Hessian is negative definite. Setting $\kappa_i=\kappa_{-i}=\kappa^{NR}$ gives
\[
\kappa^{NR}=
\frac{
\rho_1^2\{\tilde{p}k+N[(1-\phi)\tilde{p}-\kappa_0]\}(r+\sigma_B)^2
+\Lambda(\phi\tilde{p}-\tau_B)(r+\delta)^2+\{\psi\alpha-bp-\iota[(1-\phi)\tilde{p}-\kappa_0]\}(r+\delta)^2(r+\sigma_B)^2
}{(r+\sigma_B)^2[2\iota(r+\delta)^2-N\rho_1^2]}.
\]
\hfill $\square$
\section*{Proof of Proposition S3}
For Mode NP, $q^{NP}$ is independent of $\kappa^{NP}$, and
\[
\frac{\partial q^{NP}}{\partial N}
=\frac{\rho_1\tilde{p}(1-\phi)}{r+\delta}>0,
\qquad
\frac{\partial q^{NP}}{\partial\eta}
=\frac{\partial q^{NP}}{\partial\xi}=0.
\]
Direct differentiation of $\Lambda$ gives
\[
\frac{\partial\Lambda}{\partial N}
=-\eta[\rho_2-\xi(N-1)]
[\rho_2-\xi+2\xi\eta(N-1)]
-\xi[\rho_2+\xi\eta(N-1)][1-\eta(N-1)]<0,
\]
\[
\frac{\partial\Lambda}{\partial\eta}
=-(N-1)[\rho_2-\xi(N-1)]
[\rho_2-\xi+2\xi\eta(N-1)]<0,\,
\frac{\partial\Lambda}{\partial\xi}
=-(N-1)[1-\eta(N-1)]
\{\rho_2(1-\eta)+2\xi\eta(N-1)\}<0.
\]
It follows that
\[
\frac{\partial\kappa^{NP}}{\partial N}
=\frac{
\dfrac{\rho_1^2\tilde{p}(1-\phi)(r+\sigma_B)^2}{(r+\delta)^2}
+(\phi\tilde{p}+\kappa^{NP}-\kappa_0-\tilde c)
\dfrac{\partial\Lambda}{\partial N}
}{2\iota(r+\sigma_B)^2-\Lambda}
\xrightarrow{\rho_1\to0}
\frac{\phi\tilde{p}+\kappa^{NP}-\kappa_0-\tilde c}
{2\iota(r+\sigma_B)^2-\Lambda}\dfrac{\partial\Lambda}{\partial N}<0,
\]
\[
\frac{\partial\kappa^{NP}}{\partial\eta}
=\frac{\phi\tilde{p}+\kappa^{NP}-\kappa_0-\tilde c}
{2\iota(r+\sigma_B)^2-\Lambda}
\frac{\partial\Lambda}{\partial\eta}<0,
\qquad
\frac{\partial\kappa^{NP}}{\partial\xi}
=\frac{\phi\tilde{p}+\kappa^{NP}-\kappa_0-\tilde c}
{2\iota(r+\sigma_B)^2-\Lambda}
\frac{\partial\Lambda}{\partial\xi}<0.
\]
Therefore,
\[
\frac{\partial s^{NP}}{\partial N}
=\frac{\xi\eta(\phi\tilde{p}+\kappa^{NP}-\kappa_0-\tilde c)
+\chi\,\partial\kappa^{NP}/\partial N}{r+\sigma_B}>0,
\]
\[
\frac{\partial s^{NP}}{\partial\eta}
=\frac{\xi(N-1)(\phi\tilde{p}+\kappa^{NP}-\kappa_0-\tilde c)
+\chi\,\partial\kappa^{NP}/\partial\eta}{r+\sigma_B}>0,
\,
\frac{\partial s^{NP}}{\partial\xi}
=\frac{\eta(N-1)(\phi\tilde{p}+\kappa^{NP}-\kappa_0-\tilde c)
+\chi\,\partial\kappa^{NP}/\partial\xi}{r+\sigma_B}>0
\]
when $\eta$ and $\xi$ are sufficiently large.

For Mode NR, $s^{NR}$ is independent of $\kappa^{NR}$, and
\[
\frac{\partial s^{NR}}{\partial N}
=\frac{\xi\eta(\phi\tilde{p}-\tilde c)}{r+\sigma_B}>0,
\qquad
\frac{\partial s^{NR}}{\partial\eta}
=\frac{\xi(N-1)(\phi\tilde{p}-\tilde c)}{r+\sigma_B}>0,
\qquad
\frac{\partial s^{NR}}{\partial\xi}
=\frac{\eta(N-1)(\phi\tilde{p}-\tilde c)}{r+\sigma_B}>0.
\]
\[
\frac{\partial\kappa^{NR}}{\partial N}
=\frac{
\dfrac{\rho_1^2[(1-\phi)\tilde{p}+\kappa^{NR}-\kappa_0]}{(r+\delta)^2}
+\dfrac{(\phi\tilde{p}-\tilde c)}{(r+\sigma_B)^2}
\dfrac{\partial\Lambda}{\partial N}
}{2\iota-N\rho_1^2/(r+\delta)^2}
\xrightarrow{\rho_1\to0}
\frac{(\phi\tilde{p}-\tilde c)}{2\iota(r+\sigma_B)^2}
\frac{\partial\Lambda}{\partial N}<0,
\]
\[
\frac{\partial\kappa^{NR}}{\partial\eta}
=\frac{\phi\tilde{p}-\tilde c}
{(r+\sigma_B)^2[2\iota-N\rho_1^2/(r+\delta)^2]}\frac{\partial\Lambda}{\partial\eta}<0,
\qquad
\frac{\partial\kappa^{NR}}{\partial\xi}
=\frac{\phi\tilde{p}-\tilde c}
{(r+\sigma_B)^2[2\iota-N\rho_1^2/(r+\delta)^2]}\frac{\partial\Lambda}{\partial\xi}<0.
\]
Therefore,
\[
\frac{\partial q^{NR}}{\partial N}
=\frac{\rho_1}{r+\delta}\left[
(1-\phi)\tilde{p}+\kappa^{NR}-\kappa_0
+N\frac{\partial\kappa^{NR}}{\partial N}
\right]>0
\]
when $\eta$ and $\xi$ are sufficiently large, and
\[
\frac{\partial q^{NR}}{\partial\eta}
=\frac{\rho_1N}{r+\delta}\frac{\partial\kappa^{NR}}{\partial\eta}<0,
\qquad
\frac{\partial q^{NR}}{\partial\xi}
=\frac{\rho_1N}{r+\delta}\frac{\partial\kappa^{NR}}{\partial\xi}<0.
\]
\hfill $\square$

\printbibliography[title={References}]